\PassOptionsToPackage{unicode}{hyperref}
\PassOptionsToPackage{hyphens}{url}
\PassOptionsToPackage{dvipsnames,svgnames,x11names}{xcolor}
\documentclass[
]{article}

\usepackage{amsmath,amssymb}
\usepackage{iftex}
\ifPDFTeX
  \usepackage[T1]{fontenc}
  \usepackage[utf8]{inputenc}
\DeclareUnicodeCharacter{2082}{\ensuremath{_2}}
\usepackage{setspace}
  \usepackage{textcomp} 
\else 
  \usepackage{unicode-math}
  \defaultfontfeatures{Scale=MatchLowercase}
  \defaultfontfeatures[\rmfamily]{Ligatures=TeX,Scale=1}
\fi
\usepackage{lmodern}
\ifPDFTeX\else  
\fi
\IfFileExists{upquote.sty}{\usepackage{upquote}}{}
\IfFileExists{microtype.sty}{
  \usepackage[]{microtype}
  \UseMicrotypeSet[protrusion]{basicmath} 
}{}
\makeatletter
\@ifundefined{KOMAClassName}{
  \IfFileExists{parskip.sty}{%
    \usepackage{parskip}
  }{
    \setlength{\parindent}{0pt}
    \setlength{\parskip}{6pt plus 2pt minus 1pt}}
}{
  \KOMAoptions{parskip=half}}
\makeatother
\usepackage{xcolor}
\usepackage[top=1in,bottom=1in,left=1in,right=1in]{geometry}
\ifx\paragraph\undefined\else
  \let\oldparagraph\paragraph
  \renewcommand{\paragraph}[1]{\oldparagraph{#1}\mbox{}}
\fi
\ifx\subparagraph\undefined\else
  \let\oldsubparagraph\subparagraph
  \renewcommand{\subparagraph}[1]{\oldsubparagraph{#1}\mbox{}}
\fi

\providecommand{\tightlist}{%
  \setlength{\itemsep}{0pt}\setlength{\parskip}{0pt}}\usepackage{longtable,booktabs,array}
\usepackage{calc} 
\usepackage{etoolbox}
\makeatletter
\patchcmd\longtable{\par}{\if@noskipsec\mbox{}\fi\par}{}{}
\makeatother
\IfFileExists{footnotehyper.sty}{\usepackage{footnotehyper}}{\usepackage{footnote}}
\makesavenoteenv{longtable}
\usepackage{graphicx}
\makeatletter
\def\maxwidth{\ifdim\Gin@nat@width>\linewidth\linewidth\else\Gin@nat@width\fi}
\def\maxheight{\ifdim\Gin@nat@height>\textheight\textheight\else\Gin@nat@height\fi}
\makeatother
\setkeys{Gin}{width=\maxwidth,height=\maxheight,keepaspectratio}
\makeatletter
\def\fps@figure{htbp}
\makeatother
\NewDocumentCommand\citeproctext{}{}

\makeatletter
 \let\@cite@ofmt\@firstofone
 \def\@biblabel#1{}
 \def\@cite#1#2{{#1\if@tempswa , #2\fi}}
\makeatother
\newlength{\cslhangindent}
\newlength{\csllabelwidth}
\newenvironment{CSLReferences}[2] 
 {\begin{list}{}{%
  \setlength{\itemindent}{0pt}
  \setlength{\leftmargin}{0pt}
  \setlength{\parsep}{0pt}
  \ifodd #1
   \setlength{\leftmargin}{\cslhangindent}
   \setlength{\itemindent}{-1\cslhangindent}
  \fi
  \setlength{\itemsep}{#2\baselineskip}}}
 {\end{list}}
\usepackage{calc}

\makeatletter
\@ifpackageloaded{caption}{}{\usepackage{caption}}
\AtBeginDocument{%
\ifdefined\contentsname
  \renewcommand*\contentsname{Table of contents}
\else
  \newcommand\contentsname{Table of contents}
\fi
\ifdefined\listfigurename
  \renewcommand*\listfigurename{List of Figures}
\else
  \newcommand\listfigurename{List of Figures}
\fi
\ifdefined\listtablename
  \renewcommand*\listtablename{List of Tables}
\else
  \newcommand\listtablename{List of Tables}
\fi
\ifdefined\figurename
  \renewcommand*\figurename{Figure}
\else
  \newcommand\figurename{Figure}
\fi
\ifdefined\tablename
  \renewcommand*\tablename{Table}
\else
  \newcommand\tablename{Table}
\fi
}
\@ifpackageloaded{float}{}{\usepackage{float}}
\floatstyle{ruled}
\@ifundefined{c@chapter}{\newfloat{codelisting}{h}{lop}}{\newfloat{codelisting}{h}{lop}[chapter]}
\floatname{codelisting}{Listing}

\makeatother
\makeatletter
\@ifpackageloaded{caption}{}{\usepackage{caption}}
\@ifpackageloaded{subcaption}{}{\usepackage{subcaption}}
\makeatother
\makeatletter
\@ifpackageloaded{algorithm}{}{\usepackage{algorithm}}
\makeatother
\makeatletter
\@ifpackageloaded{algpseudocode}{}{\usepackage{algpseudocode}}
\makeatother
\makeatletter
\@ifpackageloaded{caption}{}{\usepackage{caption}}
\makeatother
    \makeatletter
    \newcommand\fs@nocaption{
      \def\@fs@cfont{\bfseries}
      \let\@fs@capt\floatc@plain
      \def\@fs@pre{}%
      \def\@fs@post{\kern2pt\hrule}%
      \def\@fs@mid{\hrule\kern2pt}%
      \let\@fs@iftopcapt\iftrue}
    \makeatother
  
\ifLuaTeX
  \usepackage{selnolig}  
\fi
\usepackage{bookmark}

\IfFileExists{xurl.sty}{\usepackage{xurl}}{} 
\hypersetup{
  pdftitle={Sensitivity-aware Digital Twins for CO2 Plume Monitoring under Rock-Physics Uncertainty},
  pdfauthor={Abhinav Prakash Gahlot; Felix J. Herrmann},
  pdfkeywords={Computational seismology, waveform inversion,
permeability and porosity, multi-phase flow, neural networks, and
Bayesian inference},
  colorlinks=true,
  linkcolor={blue},
  filecolor={Maroon},
  citecolor={Blue},
  urlcolor={Blue},
  pdfcreator={LaTeX via pandoc}}

\title{Sensitivity-aware Digital Twins for CO\textsubscript{2} Plume
Monitoring under Rock-Physics Uncertainty}
\author{Abhinav Prakash Gahlot \and Felix J. Herrmann}
\date{2026-11-02}

\begin{document}
\maketitle
\begin{abstract}
Reliable geological carbon storage requires accurate monitoring of
subsurface CO\textsubscript{2} plume evolution to ensure long-term
containment and storage integrity. While time-lapse seismic imaging is
central to CO\textsubscript{2} monitoring, seismic observations alone
are often insufficient to fully constrain multiphase flow under
uncertainty in reservoir properties and rock-physics models. Digital
Shadows provide a data-driven Bayesian framework for uncertainty-aware
forecasting of CO\textsubscript{2} saturation and pressure by learning
nonlinear prior-to-posterior mappings from simulated ensembles. However,
Digital Shadow predictions are sensitive to assumed rock-physics models,
and mismatch can lead to biased plume estimates. In this work, we
introduce a sensitivity-aware Digital Twin framework based on
context-conditioned amortized Bayesian inference, which accounts for
rock-physics uncertainty without requiring retraining. Rock-physics
parameters are supplied as conditioning inputs during training and
inference, allowing a single trained model to produce posterior
distributions under different rock-physics settings. We further
investigate the impact of seismic image-domain representations on the
proposed Digital Twin, with a focus on pressure prediction using
angle-dependent information derived from Radon-transformed subsurface
offset gathers. Our results show that extended image gathers improve the
joint prediction of CO\textsubscript{2} saturation and pressure relative
to reverse-time migrated images, with the combined subsurface-offset and
angle-domain representation producing the largest gains for pressure.
The proposed framework provides context-conditioned posterior
distributions for CO\textsubscript{2} saturation and pressure and
quantifies how these distributions depend on the supplied rock-physics
assumptions.
\end{abstract}

\floatname{algorithm}{Algorithm}

\renewcommand*\contentsname{Table of contents}
{
\hypersetup{linkcolor=}
\setcounter{tocdepth}{3}
}
\newcommand{\argmin}{\mathop{\mathrm{argmin}\,}\limits}
\newcommand{\argmax}{\mathop{\mathrm{argmax}\,}\limits}

\[
\def\textsc#1{\dosc#1\csod}
\def\dosc#1#2\csod{{\rm #1{\small #2}}}
\]

\section{Introduction}\label{introduction}

Geological carbon storage (GCS) is a key technology for reducing
industrial CO\textsubscript{2} emissions and supporting large-scale
climate mitigation (Ringrose 2020, 2023). Its safe deployment requires
reliable monitoring of subsurface CO\textsubscript{2} plume evolution to
ensure containment and conformance during injection and long-term
storage. Time-lapse seismic imaging is central to this monitoring task
because it provides spatially extensive information about plume
migration. Probabilistic time-lapse full-waveform inversion can quantify
uncertainty in reconstructed acoustic-property changes (Kotsi, Malcolm,
and Ely 2020; Zhang and Curtis 2024; Deng et al. 2025), but neither
seismic observations nor their acoustic reconstructions directly reveal
the multiphase-flow state. Plume-state inference additionally requires
combining seismic data with reservoir-flow physics, permeability
uncertainty, and rock-physics relationships that map CO\textsubscript{2}
saturation and pressure changes to seismic responses.

Digital Shadows (DS) have recently emerged as a promising framework for
monitoring subsurface CO\textsubscript{2} dynamics. These approaches
combine nonlinear Bayesian filtering with amortized inference\footnote{Here,
  amortization refers to learning reusable inference maps for the
  reservoir-state ensemble at a single injection site, not to
  amortization across distinct injection sites. The latter would require
  training data spanning multiple site geologies.} through generative
models (Stefan T. Radev et al. 2020) and triangular mass transport
(Spantini, Baptista, and Marzouk 2022; Gahlot et al. 2025). By
explicitly incorporating uncertainty in reservoir properties, including
permeability, DS provide probabilistic forecasts of CO\textsubscript{2}
pressure and saturation fields. This enables uncertainty to be
propagated through time and supports risk-aware monitoring and
decision-making in geological carbon storage and
CO\textsubscript{2}-enhanced oil recovery (Herrmann 2023; Gahlot et al.
2023, 2025, 2024; Orozco, Gahlot, and Herrmann 2024; Li et al. 2025).

However, the reliability of Digital Shadow estimates depends strongly on
the assumptions used in the forward modeling chain. These assumptions
include reservoir properties, initial conditions, and, importantly, the
rock-physics relationships used to map CO\textsubscript{2} saturation
and pressure changes to seismic responses. In practice, rock-physics
models are uncertain and often poorly constrained, especially at field
scale. This uncertainty is unavoidable due to spatial heterogeneity,
limited well control, scale mismatch between laboratory measurements and
field observations, and evolving saturation and stress conditions during
CO\textsubscript{2} injection (Mavko, Mukerji, and Dvorkin 2009). If the
assumed rock-physics model differs from the actual subsurface behavior,
the resulting plume forecasts can become unreliable. In this paper, we
refer to this mismatch between the training forward model and the true
observation-generating process as model misspecification (Kelly et al.
2025). When the mismatch produces seismic observations outside the
distribution represented in the training simulations, the Digital Shadow
is operating out of distribution (OOD), which can lead to erroneous
inference of the reservoir's state. This issue was demonstrated by
Gahlot and Herrmann (2025), who showed that a Digital Shadow trained
using one rock-physics model can produce incorrect plume predictions
when evaluated with seismic data generated using a different
rock-physics formulation.

\begin{figure}

\begin{minipage}{\linewidth}

\includegraphics[width=0.9\textwidth,height=\textheight]{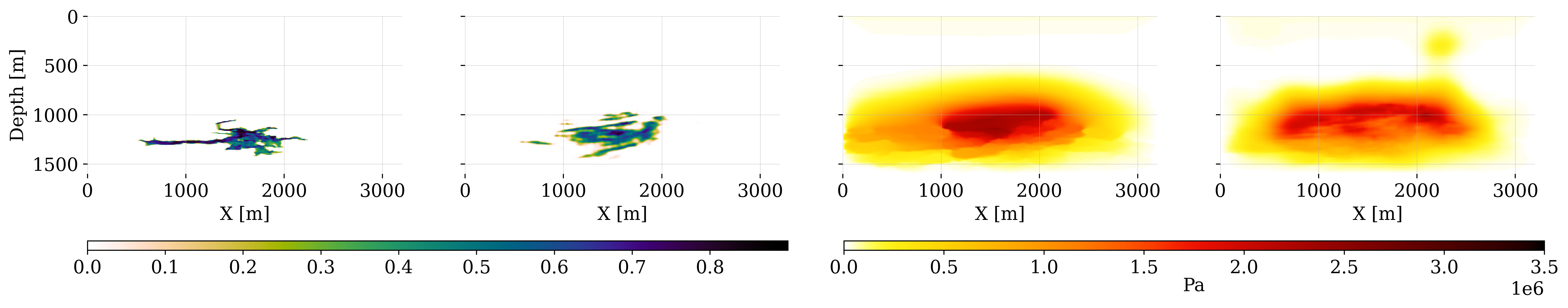}

\end{minipage}%

\caption{\label{fig-baseline-ds-misspecification}Motivating example.
From left to right: ground-truth CO\textsubscript{2} saturation, its
conditional posterior mean, ground-truth pressure perturbation, and its
conditional posterior mean. The posterior means are produced by the
baseline Digital Shadow when the seismic observations used for
evaluation are generated under a rock-physics formulation different from
the one used during training. Each ground-truth and posterior-mean pair
uses the same color scale; their disagreement illustrates the resulting
bias in the inferred plume state. Adapted from Gahlot and Herrmann
(2025).}

\end{figure}

To make this failure mode concrete,
Fig.~\ref{fig-baseline-ds-misspecification} shows a representative
example from Gahlot and Herrmann (2025). When the Digital Shadow is
trained on seismic observations generated with one rock-physics model
and then evaluated on observations generated with a different one, the
posterior means of CO\textsubscript{2} saturation and pressure
perturbation become biased. This bias illustrates the practical cost of
rock-physics misspecification in amortized plume monitoring.

To reduce sensitivity to rock-physics misspecification, Gahlot and
Herrmann (2025) proposed augmenting the training ensembles used in the
data assimilation process with multiple rock-physics realizations. These
realizations span a range of plausible saturation models, from patchy to
uniform. By exposing the neural networks underlying the Digital Shadow
to multiple seismic responses for the same CO\textsubscript{2}
distribution, this approach improves robustness and leads to more
reliable predictions under rock-physics model mismatch. However, this
strategy effectively marginalizes over rock-physics uncertainty during
training. While this marginalization improves robustness, it reduces
interpretability: the learned posterior absorbs variability across the
considered rock-physics models, which may increase uncertainty and make
it more difficult to identify the dominant sources of uncertainty in the
inferred CO\textsubscript{2} plume. In particular, it is unclear whether
uncertainty arises from seismic noise, uncertain reservoir properties,
or incorrect assumptions about the rock-physics model. More generally,
any physical process that alters the seismic response, including
stress-induced effects associated with geomechanical deformation
(Rutqvist 2012), can be interpreted within the same framework as an
additional source of forward-model variability. Because the rock-physics
variables are marginalized, the resulting posterior does not expose its
dependence on individual rock-physics assumptions.

A second limitation concerns the seismic image-domain representation
used to condition the Digital Shadow for reservoir-state inference from
time-lapse seismic observations. Reverse-time migrated (RTM) time-lapse
images provide a compact representation of plume-induced time-lapse
reflectivity changes, but apart from being initial velocity-model
dependent, they collapse the angle-dependent information present in the
wavefield. This matters for joint CO\textsubscript{2} saturation and
pressure prediction because fluid substitution and pressure-related
changes alter the acoustic properties, i.e., seismic wavespeed and
impedance, in different ways and can therefore produce different
amplitude-versus-angle responses (Kumar, Leeuwen, and Herrmann 2013;
Landrø 2001; Castagna, Swan, and Foster 1998; Grude, Landrø, and Osdal
2013). When the conditioning seismic data discard this angular
dependence, the inverse problem becomes less informative, especially for
CO\textsubscript{2}-injection induced pressure changes, which are only
indirectly expressed in zero-subsurface-offset migrated images.

Addressing these limitations requires two complementary changes:
sensitivity analysis for rock-physics uncertainty and more informative
seismic image-domain representations for joint saturation and pressure
prediction. Traditional sensitivity-analysis methods typically rely on
repeated model refitting, which limits their applicability in
large-scale or near--real-time monitoring settings because of the
computational cost involved. Similarly, training a separate inference
network for each rock-physics configuration is not feasible, as it would
also be computationally prohibitive and requires large amounts of
training data. Sensitivity-Aware Amortized Bayesian Inference (SA-ABI)
(Elsemüller et al. 2024), building on Amortized Bayesian Inference (ABI)
(Stefan T. Radev et al. 2020), instead represents multiple
context-conditioned posteriors with one inference network. Here,
amortized means that the inference cost is paid during training: once
the network is trained, posterior samples can be generated by a forward
neural-network pass without per-observation optimization (Stefan T.
Radev et al. 2020). By introducing context variables into our plume
inference network, ABI enables learning of context-aware conditional
posteriors that explicitly capture the dependence of inferred quantities
on rock-physics or other modeling assumptions. This weight-sharing
approach is appropriate when changing the rock-physics context changes
the observation model but not the underlying plume-state distribution,
so that the context-conditioned posteriors share enough structure to be
represented by one network.

For the seismic image-domain representation, migration-velocity analysis
(Symes 2008) and extended-imaging methods (Yang et al. 2021; Sava and
Vasconcelos 2011; Stolk, de Hoop, and Symes 2009; Kumar et al. 2019)
have shown that subsurface-offset common-image gathers (CIGs) preserve
more wavefield information than a migrated seismic image, or
zero-subsurface-offset sections, and can remain informative even when
the initial velocity model is imperfect (Hou and Symes 2016; Yin et al.
2024). Angle-domain common-image gathers (ADCIGs) further organize this
information by reflection angle (Rickett and Sava 2002; Sava and Fomel
2003; Mahmoudian and Margrave 2009), making them suitable for
amplitude-versus-angle analysis and for studying rock-property and fluid
indicators in complex settings (Kumar, Leeuwen, and Herrmann 2013;
Landrø 2001; Meadows 2001; Bhakta 2018; Biondi and Symes 2004).

Motivated by these two approaches, we extend our uncertainty-aware
Digital Shadow of Gahlot et al. (2025) by combining the rock-physics
augmentation of Gahlot and Herrmann (2025) with the sensitivity-aware
amortized inference framework of Elsemüller et al. (2024). Instead of
marginalizing over rock-physics models, we treat rock-physics
assumptions as context variables during training. The resulting Digital
Twin represents context-conditioned posterior distributions over
CO\textsubscript{2} saturation and pressure that can be queried by
supplying different rock-physics context values as additional inputs,
allowing changes in the inferred plume-state uncertainty to be evaluated
without rerunning the data-assimilation workflow (Gahlot, Erdinc, and
Herrmann 2025). In addition, we compare time-lapse RTM images,
subsurface-offset common-image gathers, and angle-domain common-image
gathers as conditioning inputs to assess how retained wavefield and
angle-dependent information affect joint saturation and pressure
prediction.

We use the Digital Shadow and Digital Twin terminology deliberately. We
refer to the baseline uncertainty-aware framework of Gahlot et al.
(2025) as a Digital Shadow because it provides probabilistic state
estimates conditioned on monitoring data. We use the term
sensitivity-aware Digital Twin for the proposed extension to emphasize
that its rock-physics assumptions are explicit, queryable context
variables, allowing the inferred state to be examined under alternative
plausible settings.

We evaluate the resulting framework on a Compass-2D synthetic monitoring
case study with controlled permeability and rock-physics variability.
The model is derived from seismic and well-log data from the South-West
North Sea, an area under consideration for geological carbon storage,
and preserves representative geological structure from that setting (E.
Jones et al. 2012; Yin et al. 2024). The experiments test two questions:
whether context conditioning allows the posterior to be evaluated,
without retraining, at alternative rock-physics parameter values within
the training distribution, and how subsurface-offset gathers,
angle-domain gathers, and their combination affect joint
CO\textsubscript{2} saturation and pressure prediction relative to RTM
images.

The remainder of this paper is organized as follows.
Section~\ref{sec-background} reviews ensemble Kalman filtering, Digital
Shadows for sequential Bayesian monitoring, rock-physics uncertainty,
and sensitivity-aware amortized Bayesian inference.
Section~\ref{sec-formulation} states the problem and contrasts robust
(marginalized) versus sensitivity-aware (context-conditioned) inference.
Section~\ref{sec-method} describes the sensitivity-aware Digital Twin
and the seismic image-domain representations used for conditioning.
Section~\ref{sec-case-study} presents the synthetic setup and
experiments. Section~\ref{sec-results}, Section~\ref{sec-discussion},
and Section~\ref{sec-limitations} present the results, discussion, and
limitations and future work, respectively. Section~\ref{sec-conclusions}
concludes.

\section{Background and Related Work}\label{sec-background}

This section reviews the building blocks used by the proposed
sensitivity-aware Digital Twin. We first discuss ensemble Kalman
filtering as a classical data-assimilation approach for subsurface and
geophysical inverse problems, then summarize Digital Shadows as the
amortized-inference framework extended in this work. We then review
rock-physics uncertainty as a source of model misspecification and
out-of-distribution behavior, where the latter refers to deployment-time
seismic observations falling outside the distribution represented during
training. Finally, we introduce sensitivity-aware amortized Bayesian
inference as the conditioning strategy used in Section~\ref{sec-method}.
Because the conditioning data also control what information is available
to the inference network, we briefly connect this discussion to seismic
image-domain representations, which are developed further in
Section~\ref{sec-method}.

\subsection{\texorpdfstring{Ensemble Kalman filtering for
CO\textsubscript{2}
monitoring}{Ensemble Kalman filtering for CO2 monitoring}}\label{ensemble-kalman-filtering-for-co2-monitoring}

Ensemble Kalman filtering (EnKF) is a long-standing data-assimilation
method for subsurface flow and geophysical inverse problems (Evensen
1994; Asch, Bocquet, and Nodet 2016; Carrassi et al. 2018). Applications
that combine EnKF with time-lapse seismic monitoring of
CO\textsubscript{2} plume evolution are comparatively rare; the most
directly relevant example is Bruer et al. (2025). EnKF performs
sequential Bayesian inference by propagating an ensemble of reservoir
states forward in time and updating the ensemble using incoming
observations. In the context of CO\textsubscript{2} storage, Bruer et
al. (2025) applied EnKF to assimilate linear time-lapse seismic data and
estimate CO\textsubscript{2} plume evolution. That study also
illustrates the compromises required when applying EnKF to seismic
CO\textsubscript{2} monitoring: the seismic data were represented
through a linear observation operator, and stochastic perturbations were
not introduced directly into the reservoir dynamics because doing so
would produce a nonlinear and non-Gaussian forecast distribution that
lies beyond the assumptions of standard EnKF. These choices are
consistent with the broader limitations of standard EnKF, whose update
step assumes approximately linear state-to-observation mappings and
represents state uncertainty in the dynamics through Gaussian ensemble
statistics. Extensions such as covariance localization (Houtekamer and
Mitchell 2001), variance inflation (Anderson 2007), and iterative EnKF
(Sakov, Oliver, and Bertino 2012) partially address these limitations,
but standard EnKF remains challenged by strongly nonlinear operators and
highly non-Gaussian posteriors. These challenges are especially relevant
for seismic monitoring of CO\textsubscript{2} storage, where the mapping
from CO\textsubscript{2} saturation to seismic responses is highly
nonlinear and where permeability uncertainty enters as a structured,
nonlinear perturbation of plume evolution rather than as simple additive
noise. In the present formulation, permeability is not an inferential
target and is therefore treated as a statistical nuisance parameter
(Cranmer, Brehmer, and Louppe 2020) that is marginalized when
constructing the posterior distribution of the CO\textsubscript{2}
state.

\subsection{Digital Shadows for sequential Bayesian
monitoring}\label{digital-shadows-for-sequential-bayesian-monitoring}

Digital Shadows (DS) provide a nonlinear, non-Gaussian alternative to
EnKF-style sequential Bayesian inference that relaxes the
linear-Gaussian assumptions underlying most Kalman filtering approaches.
In both EnKF and DS, the objective is to estimate the posterior
distribution of the subsurface state given sequential time-lapse
observations. Using the notation in Gahlot et al. (2025), the Bayesian
filtering problem can be written as

\begin{equation}\phantomsection\label{eq-bayes-filter}{
p(\mathbf{x}_k \mid \mathbf{y}_{1:k})
\propto
p(\mathbf{y}_k \mid \mathbf{x}_k)\,
p(\mathbf{x}_k \mid \mathbf{y}_{1:k-1}).
}\end{equation}

where \(\mathbf{x}_k\) denotes the state vector, e.g., the spatially
varying discretized CO\textsubscript{2} saturation and pressure fields,
at the discrete timestep \(k\), and \(\mathbf{y}_k\) denotes the
corresponding time-lapse seismic observations.

In the Digital Shadow framework, this posterior distribution is
approximated using a learned conditional density estimator (Cranmer,
Brehmer, and Louppe 2020; Papamakarios et al. 2021),

\begin{equation}\phantomsection\label{eq-ds-posterior}{
p(\mathbf{x}_k \mid \mathbf{y}_{1:k})
\approx
q_{\boldsymbol{\phi}}(\mathbf{x}_k \mid \mathbf{y}_{1:k}),
}\end{equation}

where \(q_{\boldsymbol{\phi}}\) is a conditional generative model with
trainable weights \(\boldsymbol{\phi}\) that provides efficient sampling
from the approximate posterior and, for normalizing-flow
implementations, tractable density evaluation. We refer to
\(q_{\boldsymbol{\phi}}\) as an amortized posterior estimator because
its learned weights are reused across observations without
per-observation optimization. The weights are learned by
simulation-based maximum likelihood on paired samples
\((\mathbf{x}_k^{(n)}, \mathbf{y}_{1:k}^{(n)}) \sim p(\mathbf{x}_k, \mathbf{y}_{1:k})\),

\[
\widehat{\boldsymbol{\phi}}_k
=
\mathop{\mathrm{argmin}\,}\limits_{\boldsymbol{\phi}}
\mathbb{E}_{(\mathbf{x}_k,\mathbf{y}_{1:k}) \sim p(\mathbf{x}_k,\mathbf{y}_{1:k})}
\left[
-\log q_{\boldsymbol{\phi}}(\mathbf{x}_k \mid \mathbf{y}_{1:k})
\right].
\]

Recent DS implementations employ conditional normalizing flows
(Papamakarios et al. 2021; Kruse et al. 2021) to represent complex,
non-Gaussian posterior distributions (Gahlot et al. 2025). Once trained,
this amortized formulation enables computationally efficient inference
at runtime: at each monitoring step \(k\), drawing posterior samples
from \(q_{\boldsymbol{\phi}}\) requires only network evaluations, in
contrast to a Kalman-style ensemble analysis update. The
InvertibleNetworks.jl implementation used here also exploits network
invertibility to recompute intermediate activations during
backpropagation, reducing training-memory requirements for
high-dimensional state fields (Orozco et al. 2024).

An important feature of Digital Shadows is the explicit treatment of
nuisance parameters. Uncertain reservoir properties, such as the
spatially varying log-permeability field \(\boldsymbol{\kappa}\), are
drawn from a prior \(p(\boldsymbol{\kappa})\) during training-set
generation and used to simulate the corresponding plume state and
seismic observation. As a result, \(\boldsymbol{\kappa}\) is implicitly
marginalized in the joint distribution of
\((\mathbf{x}_k,\mathbf{y}_{1:k})\) from which the network learns. Using
(Stefan T. Radev et al. 2023; Cranmer, Brehmer, and Louppe 2020), this
marginalization can be expressed as

\[
p(\mathbf{x}_k \mid \mathbf{y}_{1:k})
\propto
\int
p(\mathbf{y}_{1:k} \mid \mathbf{x}_k, \boldsymbol{\kappa})\,
p(\mathbf{x}_k \mid \boldsymbol{\kappa})\,
p(\boldsymbol{\kappa})\,
\mathrm{d}\boldsymbol{\kappa}.
\]

The Digital Shadow does not evaluate this integral explicitly. Instead,
the amortized density estimator is trained on simulated pairs and learns
the corresponding conditional approximation
\(q_{\boldsymbol{\phi}}(\mathbf{x}_k \mid \mathbf{y}_{1:k}) \approx p(\mathbf{x}_k \mid \mathbf{y}_{1:k})\).
This formulation allows DS to propagate uncertainty in reservoir
properties through time. The same conditional-density framework can also
combine multiple observation types by including them in the conditioning
variable \(\mathbf{y}_{1:k}\); for example, previous DS implementations
conditioned on time-lapse seismic data together with well measurements
to infer a single posterior over CO\textsubscript{2} saturation and
pressure (Herrmann 2023; Gahlot et al. 2023, 2025).

\begin{figure}

\centering{

\includegraphics[width=1\textwidth,height=\textheight]{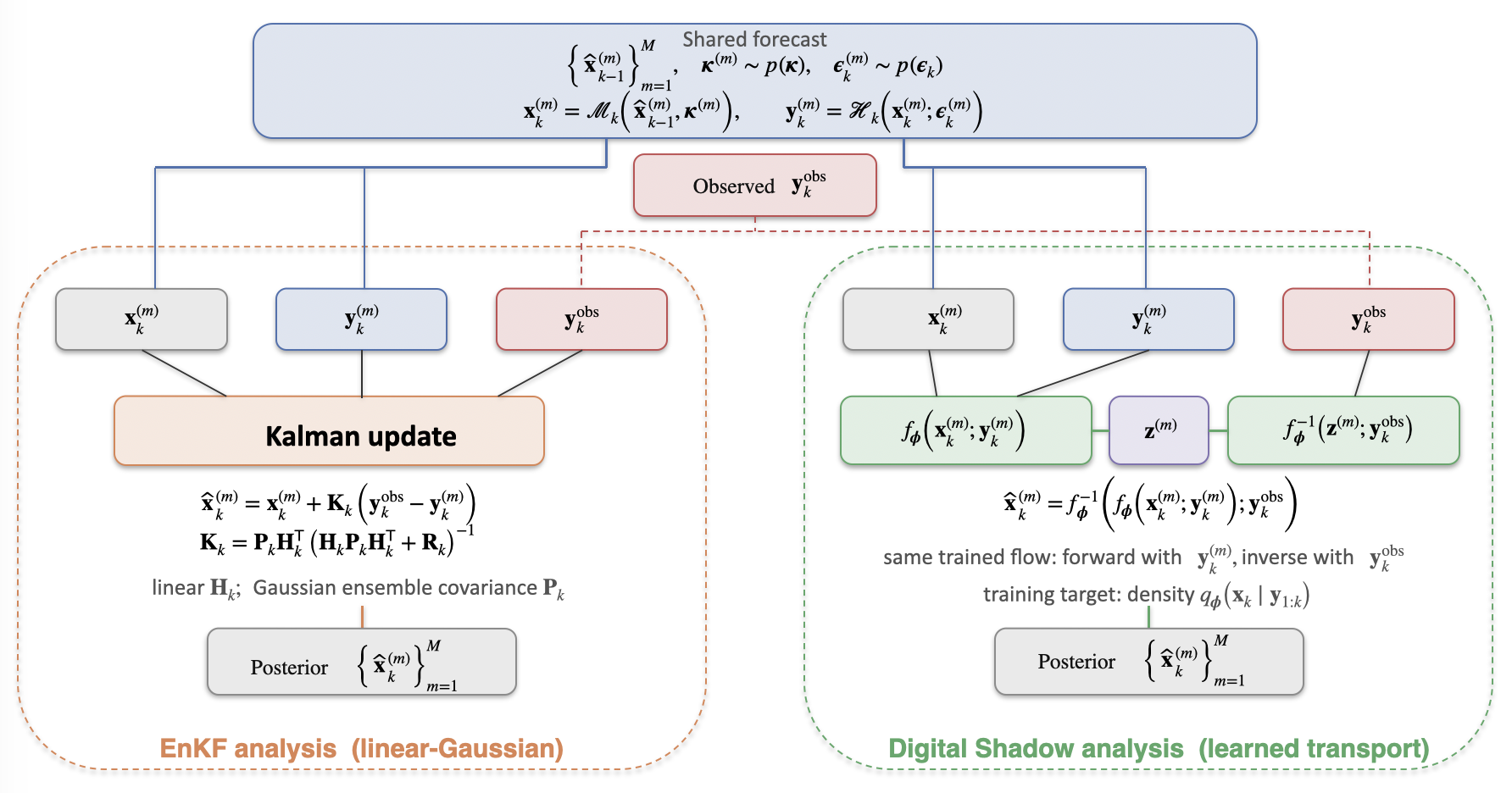}

}

\caption{\label{fig-enkf-vs-ds}Prior-to-posterior transport at
monitoring step \(k\): ensemble Kalman filter (EnKF, left) versus
Digital Shadow (right) (Spantini, Baptista, and Marzouk 2022; Gahlot et
al. 2025). Both approaches start from forecast states
\(\mathbf{x}_k^{(m)}\) obtained by propagating posterior samples through
the flow simulator with uncertain permeability
\(\boldsymbol{\kappa}^{(m)}\); corresponding simulated observations
\(\mathbf{y}_k^{(m)}\) are generated with observation noise
\(\boldsymbol{\epsilon}_k^{(m)}\). Given the field observation
\(\mathbf{y}_k^{\mathrm{obs}}\), EnKF performs a linear-Gaussian
analysis update using a Kalman gain \(\mathbf{K}_k\). The Kalman-gain
expression shown assumes the linear-observation special case
\(\mathcal{H}_k(\mathbf{x}_k;\boldsymbol{\epsilon}_k)=\mathbf{H}_k\mathbf{x}_k+\boldsymbol{\epsilon}_k\),
where the bold uppercase symbol \(\mathbf{H}_k\) denotes the linear
observation matrix and bold lowercase symbols denote vectors. The
Digital Shadow instead maps each forecast sample to a latent variable
conditioned on its simulated observation and then inverts the same
learned map conditioned on the field observation. This amortized
nonlinear transport replaces the per-step Kalman analysis.}

\end{figure}

Fig.~\ref{fig-enkf-vs-ds} contrasts the two approaches: EnKF performs a
Kalman-style analysis update at each monitoring step, whereas the
Digital Shadow replaces this update with an amortized conditional
density estimator trained on simulated state-observation pairs. In the
figure, \(\mathcal{M}_k\) denotes the reservoir-flow simulator and
\(\mathcal{H}_k\) denotes the seismic observation operator; both are
defined formally in Section~\ref{sec-formulation}. At inference,
posterior ensemble members are obtained by applying the same trained
transport map \(f_{\boldsymbol{\phi}}\) (the invertible normalizing-flow
map underlying the density \(q_{\boldsymbol{\phi}}\)) twice. First, each
forecast sample \(\mathbf{x}_k^{(m)}\) is mapped forward, conditioned on
its simulated observation \(\mathbf{y}_k^{(m)}\), to a latent code
\(\mathbf{z}^{(m)}\). The map is then inverted using the same latent
code conditioned on the field observation
\(\mathbf{y}_k^{\mathrm{obs}}\),

\begin{equation}\phantomsection\label{eq-triangular}{
\widehat{\mathbf{x}}_k^{(m)}
=
f_{\boldsymbol{\phi}}^{-1}\!\left(
f_{\boldsymbol{\phi}}\!\left(
\mathbf{x}_k^{(m)};\mathbf{y}_k^{(m)}
\right);
\mathbf{y}_k^{\mathrm{obs}}
\right).
}\end{equation}

\subsection{Rock-physics uncertainty and out-of-distribution
monitoring}\label{sec-rockphysics-background}

\begin{figure}

\centering{

\includegraphics[width=0.6\textwidth,height=\textheight]{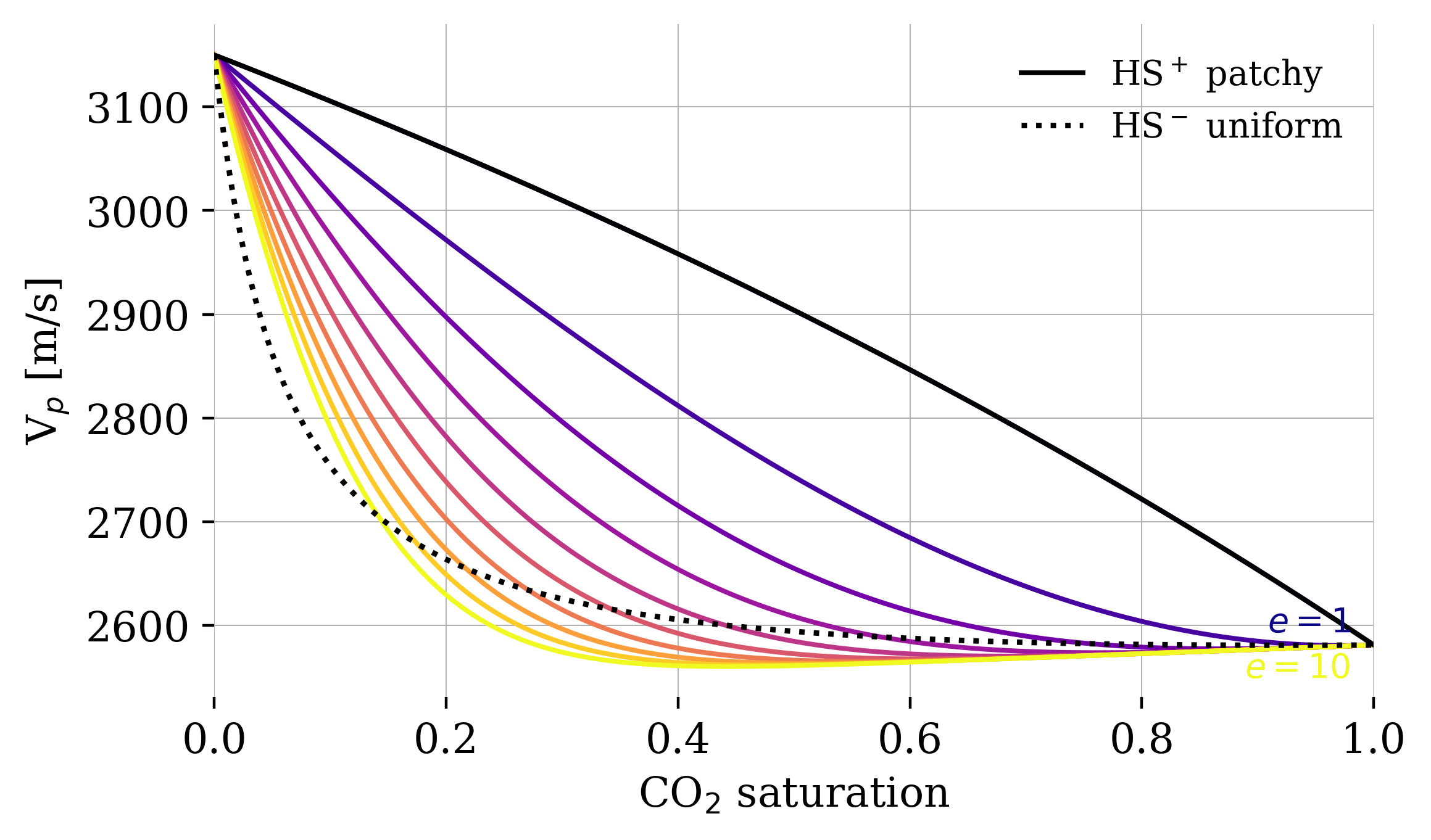}

}

\caption{\label{fig-hs-bounds-brie}Hashin-Shtrikman bounds and Brie
saturation-mixing predictions for different values of the Brie exponent
\(e\), illustrating the spread in P-wave velocity that a single
CO\textsubscript{2} saturation can produce under alternative
rock-physics parameterizations. The Brie exponent \(e\) controls the
CO\textsubscript{2}-brine mixing regime: \(e \to 1\) approaches the
patchy, Voigt-like stiff limit, whereas larger \(e\) approaches the
gas-drained limit, which lies at or below the Reuss-like uniform-mixing
bound.}

\end{figure}

During seismic monitoring of CO\textsubscript{2} storage, the
observation model
\(p(\mathbf{y}_k \mid \mathbf{x}_k,\boldsymbol{\eta})\), also known as
the likelihood, introduced in equation~\ref{eq-bayes-filter} depends on
rock-physics relationships that map CO\textsubscript{2} saturation and
pressure changes to time-lapse acoustic-property changes and,
ultimately, to time-lapse seismic responses. Common rock-physics models
introduce parameters that are uncertain and often poorly constrained at
field scale. In the models used here, the Brie exponent \(e\) controls
CO\textsubscript{2}-brine saturation mixing (Avseth, Mukerji, and Mavko
2010), while the MacBeth parameters \(E_k\) and \(P_k\) control the
magnitude and characteristic pressure scale of the pressure-dependent
elastic response (MacBeth 2004). Fig.~\ref{fig-hs-bounds-brie} makes the
saturation-mixing uncertainty concrete for P-wave velocity: the upper
and lower Hashin-Shtrikman bounds correspond to Voigt-like patchy and
Reuss-like uniform fluid-mixing limits (Mavko, Mukerji, and Dvorkin
2009), and the Brie family with exponents \(e\in[1,10]\) spans much of
this envelope, with large \(e\) approaching the gas-drained limit. At
intermediate saturations, a single CO\textsubscript{2} saturation can
therefore produce differences on the order of 100--300 m/s in \(V_p\)
depending on the assumed mixing law.

Pressure uncertainty introduces a second mechanism. Under the adopted
MacBeth relation, overpressure increases \(V_p\), while \(E_k\) controls
the response magnitude and \(P_k\) controls its pressure scale. This
pressure-induced increase can oppose the saturation-induced decrease in
\(V_p\), creating ambiguity between saturation and pressure changes.
Their separate and joint acoustic effects are quantified in
Fig.~\ref{fig-rockphysics-sensitivity} after the observation operator is
defined.

\begin{figure}

\centering{

\includegraphics[width=0.9\textwidth,height=\textheight]{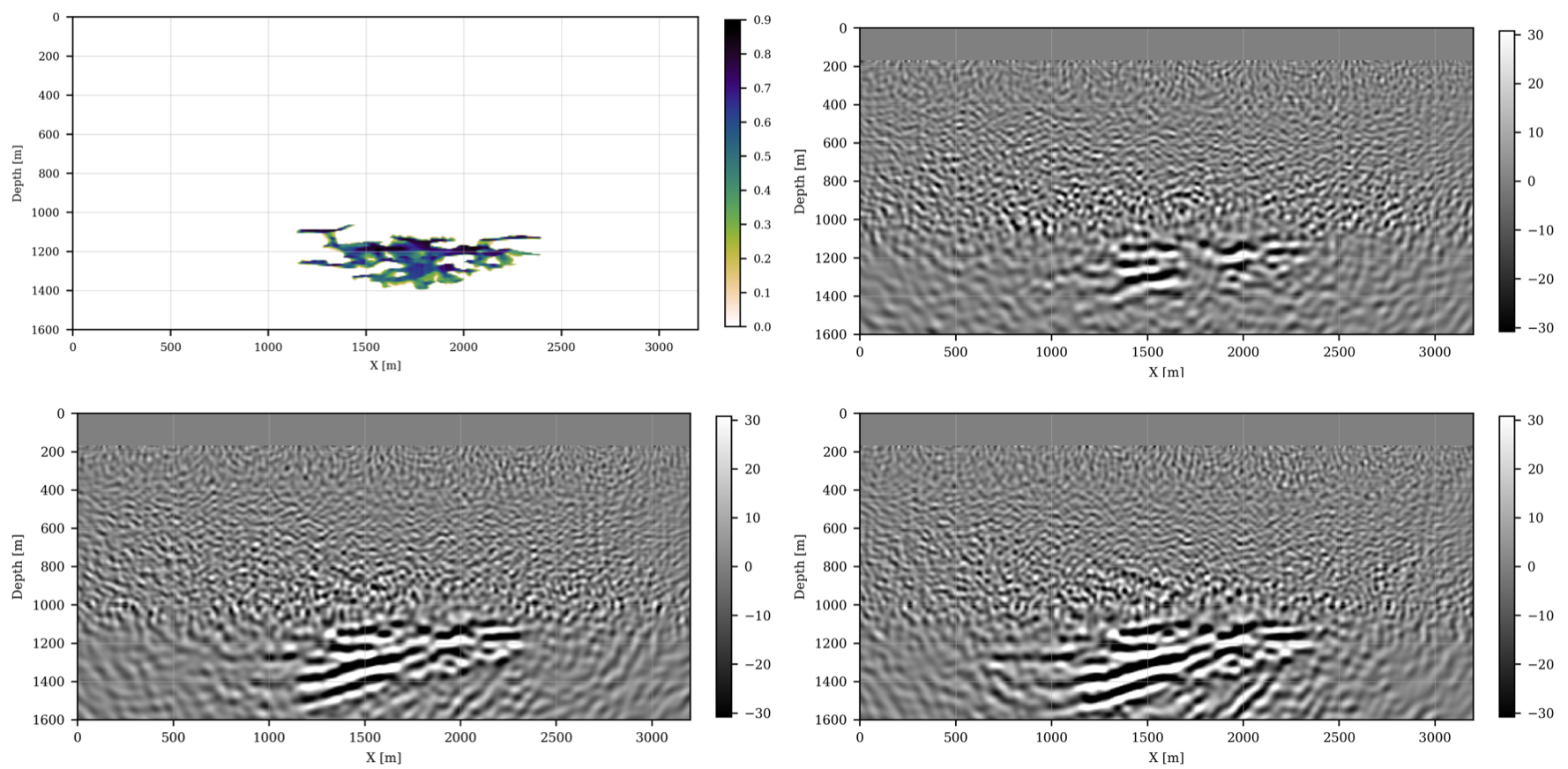}

}

\caption{\label{fig-same-plume-different-observations}Effect of
rock-physics uncertainty on seismic observations for a fixed plume
state. Both the CO\textsubscript{2} saturation and pressure-perturbation
fields are held fixed and used in the rock-physics modeling, although
only the saturation field is displayed (upper left). The other three
panels show RTM time-lapse images generated under different Brie
saturation-mixing exponents \(e\): the upper-right, lower-left, and
lower-right panels correspond to \(e=1\), \(5\), and \(10\),
respectively. Their differences demonstrate that the same plume state
can produce markedly different seismic observations when the assumed
saturation-mixing relation changes.}

\end{figure}

These rock-physics variations propagate to the seismic observations.
Even varying only the Brie exponent can produce markedly different
time-lapse seismic responses for an otherwise fixed CO\textsubscript{2}
plume state (Fig.~\ref{fig-same-plume-different-observations}). This is
a form of epistemic uncertainty, specifically uncertainty about the
observation model itself rather than about the underlying plume state,
often called model-form or structural uncertainty (Kennedy and O'Hagan
2001). This variability can place deployment-time seismic observations
outside the distribution underlying the simulations generated under a
single set of rock-physics parameter values: a model trained on
observations generated with a particular parameter set may be queried
with observations generated under different parameter values. In the
terminology introduced above, this is a form of model misspecification,
because the training forward model differs from the true
observation-generating process. This is the failure mode previewed by
Fig.~\ref{fig-baseline-ds-misspecification} in the Introduction, and it
is the behavior the inference framework in Section~\ref{sec-method} is
designed to address.

\subsection{Sensitivity-aware amortized Bayesian
inference}\label{sensitivity-aware-amortized-bayesian-inference}

Sensitivity analysis traditionally requires either refitting the
inference model under each alternative assumption or running repeated
simulation studies. Sensitivity-aware amortized Bayesian inference
(SA-ABI) (Elsemüller et al. 2024) avoids separate refitting by training
a single inference network that takes the modeling assumptions
themselves as inputs. Building on amortized Bayesian inference (ABI),
SA-ABI introduces context variables that encode alternative
forward-model configurations. The network then approximates a family of
conditional posteriors indexed by those contexts by sharing network
weights across contexts. This weight sharing is appropriate only when
the posteriors for different contexts share enough structure for one
network to represent them. In the CO\textsubscript{2} monitoring setting
considered here, this assumption is reasonable because changing the
rock-physics model changes the seismic response for a given plume, but
the underlying plume statistics are still governed by the same
multiphase-flow simulator and permeability prior.

In this way, SA-ABI performs sensitivity analysis without retraining
separate models for each rock-physics configuration. Once trained, the
inference model can be queried with different context values, such as
alternative Brie exponents or pressure-sensitivity parameters. In the
terminology of Elsemüller et al. (2024), this corresponds to
prior-predictive sensitivity analysis because the context is varied
through the simulator-induced observation distribution before posterior
inference.

For CO\textsubscript{2} storage monitoring, rock-physics variables that
control saturation mixing and pressure sensitivity can therefore be
treated as conditioning variables so that the posterior retains
dependence on those assumptions. The next section formalizes this idea
for sequential CO\textsubscript{2} monitoring and distinguishes between
marginalizing over rock-physics uncertainty and conditioning on it.

\section{Problem Formulation}\label{sec-formulation}

This section formulates the sequential CO\textsubscript{2} monitoring
problem used throughout this paper. At each monitoring timestep, the
objective is to infer the posterior distribution of the subsurface state
from all observations collected up to that timestep and to characterize
how this posterior changes with the queried rock-physics context. We
first define the state dynamics and observation models, then contrast
two ways of handling rock-physics model uncertainty: marginalizing over
it in the Digital Shadow or conditioning on it explicitly in the
proposed Digital Twin.

\subsection{State dynamics and uncertain reservoir
properties}\label{state-dynamics-and-uncertain-reservoir-properties}

Let \(\mathbf{x}_k \in \mathbb{R}^{n_x}\) denote the time-dependent
subsurface state at monitoring time steps \(k=1,\ldots,K\). Following
Gahlot et al. (2025), we write this state as the collection of the
CO\textsubscript{2} saturation field and the induced
pressure-perturbation field,
\(\mathbf{x}_k = \{\mathbf{x}_k[S_{\mathrm{CO_2}}], \mathbf{x}_k[\delta p]\}\).
The state evolution is governed by a nonlinear multiphase-flow
simulation,

\begin{equation}\phantomsection\label{eq-dynamics}{
\mathbf{x}_k = \mathcal{M}_k\left(\mathbf{x}_{k-1},\boldsymbol{\kappa}_k;t_{k-1},t_k\right)
= \mathcal{M}_k\left(\mathbf{x}_{k-1},\boldsymbol{\kappa}_k\right), \qquad
\boldsymbol{\kappa}_k \sim p(\boldsymbol{\kappa}), \quad k=1,\ldots,K .
}\end{equation}

Here, \(\mathcal{M}_k\) denotes the multiphase fluid-flow operator that
advances the saturation and pressure-perturbation fields from the
previous timestep \(t_{k-1}\) to the current timestep \(t_k\),
implemented in this work with the open-source reservoir simulator
\texttt{JutulDarcy.jl} (Møyner, Bruer, and Yin 2023; Gahlot et al.
2025). The permeability field \(\boldsymbol{\kappa}_k\) controls plume
migration and pressure buildup, but is uncertain and only known through
a prior distribution \(p(\boldsymbol{\kappa})\), established following
the stochastic baseline construction of Gahlot et al. (2025) and
detailed in Section~\ref{sec-case-study}. We therefore treat
permeability as a stochastic nuisance parameter: it affects the
simulated state transition density, but it is not the quantity inferred
by the Digital Shadow.

\subsection{Observation model and rock-physics
uncertainty}\label{observation-model-and-rock-physics-uncertainty}

At each monitoring timestep, the subsurface state \(\mathbf{x}_k\) is
mapped to simulated geophysical data
\(\mathbf{y}_k \in \mathbb{R}^{n_y}\) through a nonlinear observation
operator,

\begin{equation}\phantomsection\label{eq-observation}{
\mathbf{y}_k
=
\mathcal{H}_k(\mathbf{x}_k; \boldsymbol{\eta}, \boldsymbol{\epsilon}_k),
}\end{equation}

where \(\mathcal{H}_k\) denotes the composition of a rock-physics map
from saturation and pressure perturbations to time-lapse differences in
acoustic properties, namely density and P-wave velocity, relative to the
pre-injection baseline state, followed by seismic wave propagation,
addition of shot-record noise \(\boldsymbol{\epsilon}_k\), and imaging
into the data representation used by the Digital Shadow. The context
vector \(\boldsymbol{\eta}=(e,E_k,P_k)\) collects the Brie and MacBeth
parameters introduced in Section~\ref{sec-rockphysics-background}; we
use \(\boldsymbol{\eta}\) throughout the remainder of the paper as
shorthand for these rock-physics variables.

\begin{figure}

\centering{

\includegraphics[width=1\textwidth,height=\textheight]{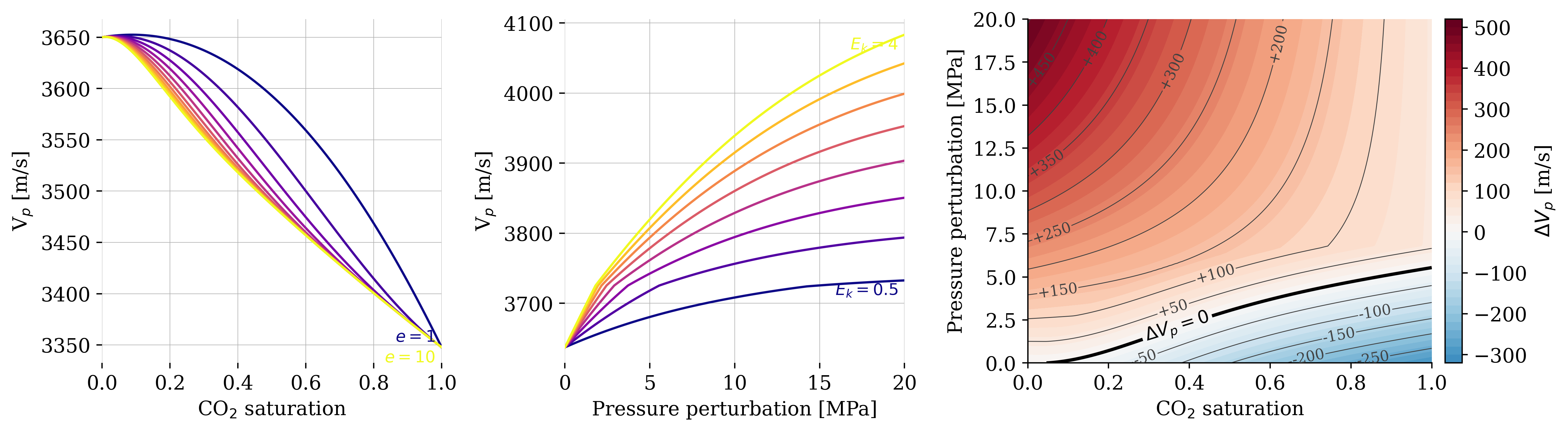}

}

\caption{\label{fig-rockphysics-sensitivity}Rock-physics sensitivity
evaluated using the operator in equation~\ref{eq-observation} at a
representative spatial location in the Compass sandstone reservoir
(\(V_p=3.65\) km/s, \(\rho_0=2.3\) g/cm\(^3\), \(\phi=0.25\), and
reservoir depth \(1500\) m). \textbf{Left:} P-wave velocity as a
function of CO\textsubscript{2} saturation for Brie exponents
\(e\in\{1,\ldots,10\}\) at zero pressure perturbation. \textbf{Middle:}
P-wave velocity as a function of reservoir-pressure perturbation for
\(E_k\in\{0.5,1.0,\ldots,4.0\}\), with \(S_g=0.3\), \(P_k=10\) MPa, and
\(e=1\). \textbf{Right:} Joint response
\(\Delta V_p=V_p(S_g,\delta p)-V_p(0,0)\) over the saturation-pressure
plane at the reference parameter values
\(\boldsymbol{\eta}^{\star}=(4,3,10)\), with \(P_k\) expressed in MPa.
Thin contours are shown every \(50\) m/s, and the bold curve traces the
\(\Delta V_p=0\) locus. All panels use the same saturation-mixing and
pressure-dependent fluid-property calculations employed during
training.}

\end{figure}

Rock-physics uncertainty enters the inference problem through
\(\boldsymbol{\eta}\) because these parameters control the likelihood
term \(p(\mathbf{y}_k \mid \mathbf{x}_k,\boldsymbol{\eta})\). For a
fixed state \(\mathbf{x}_k\), different context values can therefore
produce different density and P-wave velocity perturbations and,
ultimately, different seismic images.
Fig.~\ref{fig-rockphysics-sensitivity} illustrates the separate and
joint acoustic responses at a representative spatial location in the
Compass sandstone reservoir. The left and middle panels show sensitivity
to the Brie exponent and MacBeth amplitude, respectively. The right
panel shows that the saturation-induced decrease and pressure-induced
increase in \(V_p\) can offset one another along a \(\Delta V_p=0\)
contour. Here, \(\delta p\) is the pressure perturbation in the
reservoir state, whereas \(P_k\) is the characteristic-pressure
parameter of the MacBeth relation. This local cancellation means that
one P-wave velocity change can be consistent with multiple
saturation-pressure pairs, motivating joint inference of both state
variables; it does not imply cancellation across the entire plume, where
saturation and pressure generally have different spatial distributions.

\begin{figure}

\centering{

\includegraphics[width=0.9\textwidth,height=\textheight]{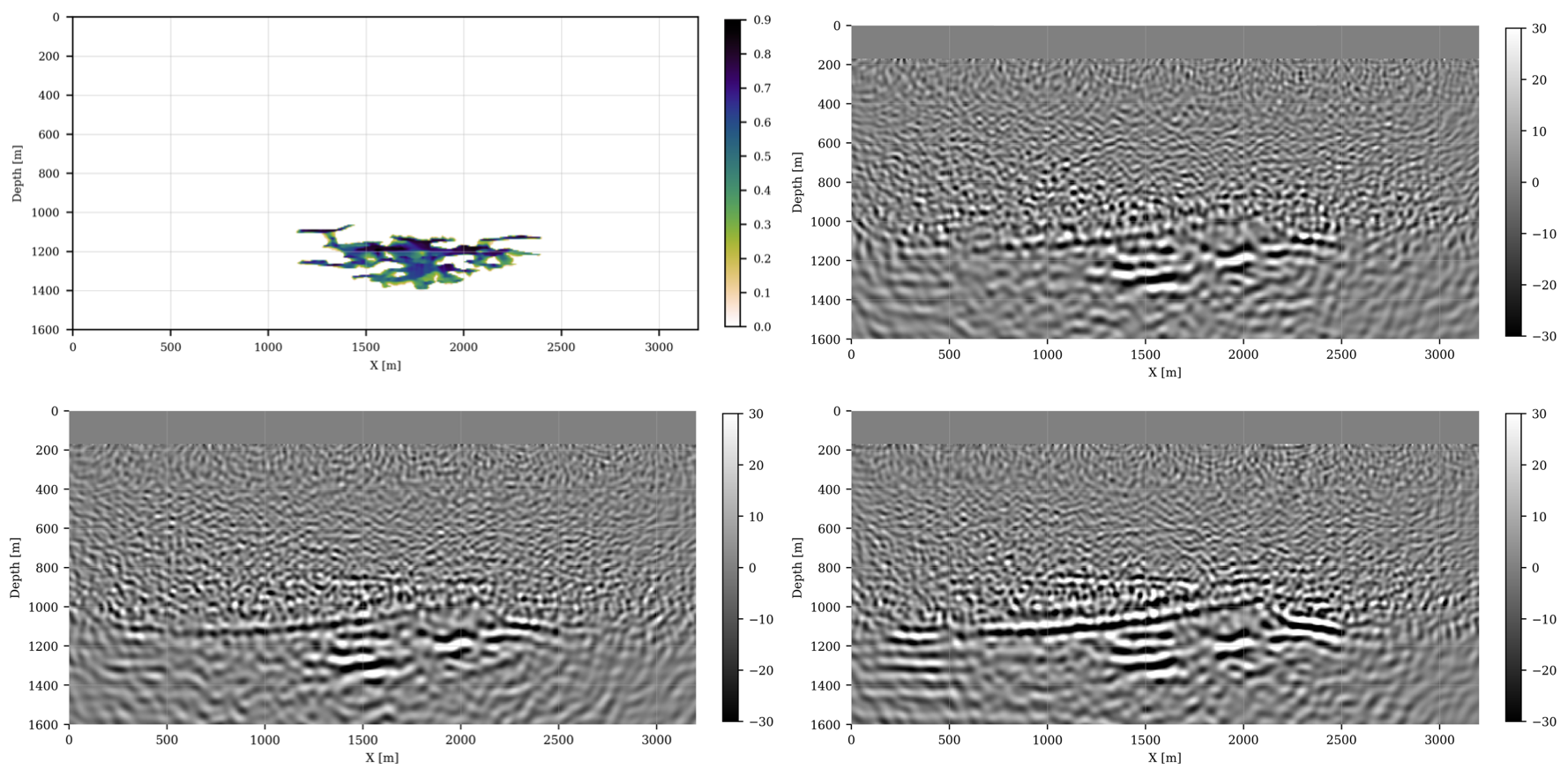}

}

\caption{\label{fig-same-plume-different-observations-brie-mcb}Effect of
combined rock-physics uncertainty on seismic observations for a fixed
plume state. The CO\textsubscript{2} saturation and
pressure-perturbation fields are held fixed, although only the
saturation field is displayed (upper left). The other three panels show
RTM time-lapse images generated under three different combinations of
the Brie exponent \(e\), MacBeth pressure-sensitivity amplitude \(E_k\),
and characteristic pressure \(P_k\). The upper-right, lower-left, and
lower-right panels correspond to \((e,E_k,P_k)=(1,0.5,5)\),
\((5,2,10)\), and \((10,4,15)\), respectively. Their differences
demonstrate the additional observation variability introduced by
changing all three components of \(\boldsymbol{\eta}\).}

\end{figure}

These acoustic sensitivities propagate to the seismic observations.
Jointly varying all three components of the context, \(e\), \(E_k\), and
\(P_k\), introduces additional observation variability for a fixed plume
state, as illustrated in
Fig.~\ref{fig-same-plume-different-observations-brie-mcb}.

\subsection{Sequential Bayesian
formulation}\label{sequential-bayesian-formulation}

At monitoring time \(k\), Bayes' rule expresses the posterior
distribution of the state conditioned on all observations collected up
to that time as

\begin{equation}\phantomsection\label{eq-bayes-filter-formulation}{
p(\mathbf{x}_k \mid \mathbf{y}_{1:k})
\propto
p(\mathbf{y}_k \mid \mathbf{x}_k)\,
p(\mathbf{x}_k \mid \mathbf{y}_{1:k-1}),
}\end{equation}

where \(p(\mathbf{x}_k \mid \mathbf{y}_{1:k-1})\) can be regarded as the
prior at timestep \(k\) and is approximated by the forecast samples in
equation~\ref{eq-forecast-sampling},

\begin{equation}\phantomsection\label{eq-forecast-sampling}{
\mathbf{x}_k^{(n)}
=
\mathcal{M}_k\left(\mathbf{x}_{k-1}^{(n)}, \boldsymbol{\kappa}_k^{(n)}\right),
\qquad
\mathbf{x}_{k-1}^{(n)}
\sim
p\left(\mathbf{x}_{k-1} \mid \mathbf{y}_{1:k-1}\right),
\qquad
\boldsymbol{\kappa}_k^{(n)}
\sim
p(\boldsymbol{\kappa}).
}\end{equation}

In the presence of uncertain reservoir properties and rock physics, the
likelihood \(p(\mathbf{y}_k\mid\mathbf{x}_k,\boldsymbol{\eta})\) depends
on the rock-physics context \(\boldsymbol{\eta}\), whereas the forecast
distribution depends on the uncertain permeability
\(\boldsymbol{\kappa}\) through the state-transition operator
\(\mathcal{M}_k\). As reviewed in Section~\ref{sec-background}, initial
Digital Shadow implementations marginalized over \(\boldsymbol{\kappa}\)
during simulation-based training by drawing permeability fields from
\(p(\boldsymbol{\kappa})\) when generating the training ensemble. Below
we introduce the rock-physics prior \(p(\boldsymbol{\eta})\) and
contrast two treatments of rock-physics uncertainty: marginalizing over
\(\boldsymbol{\eta}\) or conditioning on \(\boldsymbol{\eta}\)
explicitly.

\subsection{Handling rock-physics uncertainty: marginalization versus
conditioning}\label{handling-rock-physics-uncertainty-marginalization-versus-conditioning}

Augmenting the training ensemble with multiple rock-physics realizations
provides one way to reduce sensitivity to rock-physics misspecification.
The intuition is that when the inference network sees, during training,
multiple seismic responses corresponding to the same plume state under
different rock-physics assumptions, the learned posterior absorbs this
variability and becomes less tied to any single rock-physics model at
inference time. For each simulated state \(\mathbf{x}_k^{(m)}\), we draw
\(J\) rock-physics contexts
\(\boldsymbol{\eta}^{(j)} \sim p(\boldsymbol{\eta})\), \(j=1,\ldots,J\),
where \(p(\boldsymbol{\eta})\) denotes the prior over the rock-physics
context vector \(\boldsymbol{\eta}=(e,E_k,P_k)\). In this study, the
three components are assigned independent uniform priors over the ranges
listed in Table~\ref{tbl-hyperparams} in
\hyperref[sec-hyperparams]{Appendix A}. We then apply the following
rock-physics operator:

\[
\mathcal{R}: \left(\mathbf{x}_k^{(m)}, \boldsymbol{\eta}^{(j)}\right)
\mapsto
\left(\Delta \rho_k^{(m,j)}, \Delta V_{p,k}^{(m,j)}\right),
\]

For each state, applying \(\mathcal{R}\) to the \(J\) context draws
produces multiple pairs of density and P-wave velocity changes. These
time-lapse acoustic-property changes in turn serve as input to nonlinear
seismic modeling, followed by imaging, represented by the observation
operator in equation~\ref{eq-observation}. Thus, multiple time-lapse
seismic observations are generated from one and the same plume state,
each corresponding to a different rock-physics model.

Training a Digital Shadow on the augmented pairs
\(\left\{\left(\mathbf{x}_k^{(m)},\mathbf{y}_k^{(m,j)}\right)\right\}_{m=1,\ldots,M;\; j=1,\ldots,J}\),
where \(M\) is the number of simulated plume states and \(J\) is the
number of rock-physics realizations per plume, yields a posterior
approximation that is marginal with respect to \(\boldsymbol{\eta}\),

\begin{equation}\phantomsection\label{eq-ds-rockphysics-marginalization}{
q_{\boldsymbol{\phi}}(\mathbf{x}_k \mid \mathbf{y}_{1:k})
\approx
p(\mathbf{x}_k \mid \mathbf{y}_{1:k}),
}\end{equation}

where the right-hand side is induced by the training distribution in
which \(\boldsymbol{\eta}\) has been sampled from
\(p(\boldsymbol{\eta})\). Consequently, the rock-physics context is
integrated out under \(p(\boldsymbol{\eta})\), analogous to the
treatment of permeability in the initial Digital Shadow setup reviewed
in Section~\ref{sec-background}, and the learned posterior approximation
is not conditioned on \(\boldsymbol{\eta}\).

While this approach improves robustness to rock-physics
misspecification, meaning mismatch between the rock-physics model used
to generate training data and the true observation-generating process at
inference time, it produces a marginal posterior that averages over the
rock-physics prior. This averaging can improve inference under mismatch,
but it does not reveal which rock-physics context is most consistent
with the observed data or how the plume estimate changes as
\(\boldsymbol{\eta}\) varies.

To enable explicit sensitivity analysis, we instead seek a conditional
posterior representation of the form,

\begin{equation}\phantomsection\label{eq-sensitivity-aware-posterior}{
p(\mathbf{x}_k \mid \mathbf{y}_{1:k}, \boldsymbol{\eta})
\approx
q_{\boldsymbol{\phi}}(\mathbf{x}_k \mid \mathbf{y}_{1:k}, \boldsymbol{\eta}),
}\end{equation}

where \(\boldsymbol{\eta}\) is treated as a conditioning input rather
than a marginalized nuisance parameter. During training,
\(\boldsymbol{\eta}\) is sampled from \(p(\boldsymbol{\eta})\) together
with the simulated state-observation pairs; at inference time, the user
specifies \(\boldsymbol{\eta}\), or evaluates a set of values drawn from
a chosen range, to obtain the corresponding context-conditioned
posterior for each choice.

In this formulation, the inference network learns a family of
conditional posteriors indexed by rock-physics context, allowing the
effect of \(\boldsymbol{\eta}\) on plume predictions to be queried
directly at inference time. Rather than training a separate inference
network for each rock-physics configuration, we represent these
context-dependent posteriors with a single weight-shared neural network.
This weight sharing is appropriate here because changing
\(\boldsymbol{\eta}\) changes the rock-physics map, and therefore the
seismic response for a fixed CO\textsubscript{2} plume, but not the
plume dynamics or permeability prior that generate the state
distribution. The different context-conditioned posteriors therefore
share enough statistical structure to be represented by one amortized
network.

Taken together, the formulations above define the inference task
addressed in this paper: given sequential seismic observations
\(\mathbf{y}_{1:k}\), uncertain permeability fields sampled from
\(p(\boldsymbol{\kappa})\), and ambiguous rock-physics context variables
\(\boldsymbol{\eta}\), learn an amortized posterior approximation
\(q_{\boldsymbol{\phi}}(\mathbf{x}_k \mid \mathbf{y}_{1:k}, \boldsymbol{\eta})\)
for CO\textsubscript{2} saturation and pressure perturbations. The key
distinction from a marginalized Digital Shadow is that
\(\boldsymbol{\eta}\) remains available as an input at inference time.
The next section describes how the baseline Digital Shadow architecture
can be extended into a sensitivity-aware Digital Twin by incorporating
\(\boldsymbol{\eta}\) through context encoding and feature-wise
modulation.

\section{Method: Sensitivity-Aware Digital Twin}\label{sec-method}

The proposed sensitivity-aware Digital Twin extends the baseline Digital
Shadow of Gahlot et al. (2025) by training a single amortized posterior
estimator across multiple rock-physics contexts and by passing the
rock-physics variables \(\boldsymbol{\eta}\) explicitly to the inference
neural network. This gives two concrete capabilities: reduced dependence
on any single assumed rock-physics model through shared training across
contexts, and context-conditioned posterior samples that can be queried
for different \(\boldsymbol{\eta}\) values without retraining.

\subsection{Overview of the Digital Twin
workflow}\label{overview-of-the-digital-twin-workflow}

The proposed Digital Twin retains the two-phase Digital Shadow workflow.
During the offline training phase, simulated ensembles of
CO\textsubscript{2} saturation and pressure-perturbation fields are
generated with JutulDarcy.jl (Møyner, Bruer, and Yin 2023; Gahlot et al.
2025) under permeability draws
\(\boldsymbol{\kappa}\sim p(\boldsymbol{\kappa})\), and matching
time-lapse seismic observations are generated by applying rock-physics,
wave-propagation, and imaging operators using JUDI.jl (Louboutin et al.
2023; Witte et al. 2019), which builds on the Devito finite-difference
framework (Louboutin et al. 2019). During the online monitoring phase,
the trained network is queried with observed time-lapse seismic data and
a chosen rock-physics context \(\boldsymbol{\eta}\) to produce posterior
samples at each monitoring timestep.

The online phase is a nonlinear Bayesian filtering problem: at each
timestep \(k\), a forecast step propagates the previous posterior sample
through the nonlinear dynamics of equation~\ref{eq-dynamics}, and an
analysis/prediction step conditions the resulting predictive
distribution on the newly acquired field observation
\(\mathbf{y}_k^{\mathrm{obs}}\). In the Kalman filter, the analysis step
is derived analytically under linear-Gaussian assumptions; here it is a
learned nonlinear triangular mass-transport map (Marzouk et al. 2017;
Spantini, Baptista, and Marzouk 2022), realized by the amortized
conditional normalizing flow (Papamakarios et al. 2021)
\(q_{\boldsymbol{\phi}}\) introduced above.

Following Gahlot et al. (2025), each monitoring timestep consists of
\(\textsc{Forecast}\), \(\textsc{Training}\), and \(\textsc{Analysis}\)
procedures, stated explicitly for the augmentation baseline in
Algorithm~\ref{alg-robust-ds} and for the proposed method in
Algorithm~\ref{alg-sa-ds}. The proposed method is trained on

\begin{equation}\phantomsection\label{eq-training-triples}{
\mathcal{D}_k=
\left\{
\left(\mathbf{x}_k^{(m)},
\left(\mathbf{y}_k^{(m,j)},\boldsymbol{\eta}^{(m,j)}\right)\right)
\right\}_{m=1,j=1}^{M,J},
}\end{equation}

containing \(M\!\times\!J\) state-observation-context triples. In each
triple, \(\mathbf{x}_k^{(m)}\) is the target state, while the inner
parenthesized pair
\(\bigl(\mathbf{y}_k^{(m,j)},\boldsymbol{\eta}^{(m,j)}\bigr)\) contains
the conditioning inputs. Thus, each forecast state is paired with \(J\)
independently sampled rock-physics contexts and noise realizations. The
line-by-line differences between the two workflows are summarized after
Algorithm~\ref{alg-sa-ds}.

\subsection{Rock-physics augmentation
baseline}\label{rock-physics-augmentation-baseline}

The augmentation baseline of Gahlot and Herrmann (2025) pairs every
simulated plume state with \(J\) seismic observations generated under
independently sampled rock-physics parameter values and noise
realizations. It trains the Digital Shadow on the resulting
\(M\!\times\!J\) state-observation pairs but does not provide
\(\boldsymbol{\eta}\) to the inference network. Rock-physics variability
is therefore marginalized as in
equation~\ref{eq-ds-rockphysics-marginalization}: the baseline can
reduce dependence on a single assumed model, but it cannot expose how
the posterior changes with a specified context.
Algorithm~\ref{alg-robust-ds} states this reference workflow.

\floatstyle{ruled}
\restylefloat{algorithm}
\algrenewcommand{\algorithmiccomment}[1]{ // #1}
\begin{algorithm}[htb!]
\caption{\label{alg-robust-ds}Robust Digital Shadow via Rock-Physics Augmentation (Baseline)}
\begin{algorithmic}[1]
\Require{
Reservoir property prior $p(\boldsymbol{\kappa})$,
rock-physics prior $p(\boldsymbol{\eta})$,
observation noise model $p(\boldsymbol{\epsilon}_k)$,
previous posterior ensemble $\{\widehat{\mathbf{x}}_{k-1}^{(m)}\}_{m=1}^M$,
number of rock-physics replicas per state $J$
}

\Ensure{
Updated posterior ensemble
$\{\widehat{\mathbf{x}}_k^{(m)}\}_{m=1}^M$
}

\Procedure{Forecast}{$p(\boldsymbol{\kappa}),p(\boldsymbol{\eta}),p(\boldsymbol{\epsilon}_k),\{\widehat{\mathbf{x}}_{k-1}^{(m)}\}_{m=1}^M,J$}
  \For{$m=1,\ldots,M$}
    \State Sample permeability: $\boldsymbol{\kappa}^{(m)}\sim p(\boldsymbol{\kappa})$
    \State Propagate state:
      $\mathbf{x}_k^{(m)}=\mathcal{M}_k(\widehat{\mathbf{x}}_{k-1}^{(m)},\boldsymbol{\kappa}^{(m)})$
    \For{$j=1,\ldots,J$}
      \State Sample rock-physics context: $\boldsymbol{\eta}^{(m,j)}\sim p(\boldsymbol{\eta})$
      \State Sample shot-record noise: $\boldsymbol{\epsilon}_k^{(m,j)}\sim p(\boldsymbol{\epsilon}_k)$
      \State Simulate observation:
        $\mathbf{y}_k^{(m,j)}=\mathcal{H}_k(\mathbf{x}_k^{(m)};\boldsymbol{\eta}^{(m,j)},\boldsymbol{\epsilon}_k^{(m,j)})$
    \EndFor
  \EndFor
  \State \Return $\mathcal{D}_k^{\mathrm{base}}=\{(\mathbf{x}_k^{(m)},\mathbf{y}_k^{(m,j)})\}_{m=1,j=1}^{M,J}$
\EndProcedure

\Procedure{Training}{$\mathcal{D}_k^{\mathrm{base}}$}
  \State \textit{No context is passed to the network}
  \State Train $(f_{\boldsymbol{\phi}},s_{\boldsymbol{\psi}})$ on the state-observation pairs using the conditional-flow loss
  \State \Return $(\widehat{\boldsymbol{\phi}}_k,\widehat{\boldsymbol{\psi}}_k)$
\EndProcedure

\Procedure{Analysis}{$\mathbf{y}_k^{\mathrm{obs}},\mathcal{D}_k^{\mathrm{base}},\widehat{\boldsymbol{\phi}}_k,\widehat{\boldsymbol{\psi}}_k$}
  \State Use the fixed $M$ source pairs
    $(\mathbf{x}_k^{(\ell)},\mathbf{y}_k^{(\ell)})\in\mathcal{D}_k^{\mathrm{base}}$,
    $\ell=1,\ldots,M$
  \State Compute observation summary:
    $\mathbf{h}^{\mathrm{obs}}=s_{\widehat{\boldsymbol{\psi}}_k}(\mathbf{y}_k^{\mathrm{obs}})$
  \For{$\ell=1,\ldots,M$}
    \State Compute source summary:
      $\mathbf{h}^{(\ell)}=s_{\widehat{\boldsymbol{\psi}}_k}(\mathbf{y}_k^{(\ell)})$
    \State Map source pair to its latent code:
      $\mathbf{z}_k^{(\ell)}=f_{\widehat{\boldsymbol{\phi}}_k}(\mathbf{x}_k^{(\ell)};\mathbf{h}^{(\ell)})$
    \State Apply the joint-to-conditional transport:
      $\widehat{\mathbf{x}}_k^{(\ell)}=f_{\widehat{\boldsymbol{\phi}}_k}^{-1}(\mathbf{z}_k^{(\ell)};\mathbf{h}^{\mathrm{obs}})$
  \EndFor
  \State \Return $\{\widehat{\mathbf{x}}_k^{(\ell)}\}_{\ell=1}^M$
\EndProcedure

\end{algorithmic}
\end{algorithm}
\floatstyle{plain}

\subsection{Sensitivity-aware amortized inference with rock-physics
context}\label{sensitivity-aware-amortized-inference-with-rock-physics-context}

To enable explicit querying about rock-physics uncertainty, we extend
the Digital Shadow formulation by introducing rock-physics context
variables into the amortized inference network. Rather than
marginalizing over rock-physics assumptions, we condition the posterior
estimator on \(\boldsymbol{\eta}\), the rock-physics context used to
generate the seismic response.

The resulting conditional posterior approximation (see
equation~\ref{eq-sensitivity-aware-posterior}) uses a single amortized
inference network \(q_{\boldsymbol{\phi}}\) shared across rock-physics
contexts. The validity of this weight sharing is summarized in
Section~\ref{sec-formulation}: changing \(\boldsymbol{\eta}\) changes
the saturation-and-pressure-to-seismic map, but the underlying plume
dynamics and permeability prior remain unchanged, so the
context-conditioned posteriors share enough structure to be represented
by one network. For a fixed observed time-lapse seismic data set
\(\mathbf{y}_{1:k}^{\mathrm{obs}}\), the trained network can be queried
repeatedly with different values of \(\boldsymbol{\eta}\) to evaluate
how the posterior plume estimate changes across those context values.

Algorithm~\ref{alg-sa-ds} summarizes the complete sensitivity-aware
workflow.

\floatstyle{ruled}
\restylefloat{algorithm}
\algrenewcommand{\algorithmiccomment}[1]{ // #1}
\begin{algorithm}[htb!]
\caption{\label{alg-sa-ds}Sensitivity-Aware Digital Twin via Rock-Physics Context Conditioning}
\begin{algorithmic}[1]
\Require{
Reservoir property prior $p(\boldsymbol{\kappa})$,
rock-physics prior $p(\boldsymbol{\eta})$,
observation noise model $p(\boldsymbol{\epsilon}_k)$,
previous posterior ensemble
$\{\widehat{\mathbf{x}}_{k-1}^{(m)}\}_{m=1}^M$,
number of context-noise draws per state $J$
}

\Ensure{
Context-conditioned posterior ensemble
$\{\widehat{\mathbf{x}}_k^{(m)}(\boldsymbol{\eta})\}_{m=1}^M$
at a chosen context $\boldsymbol{\eta}$
}

\Procedure{Forecast}{$p(\boldsymbol{\kappa}),p(\boldsymbol{\eta}),
p(\boldsymbol{\epsilon}_k),
\{\widehat{\mathbf{x}}_{k-1}^{(m)}\}_{m=1}^M,J$}
  \For{$m=1,\ldots,M$}
    \State Sample permeability:
      $\boldsymbol{\kappa}^{(m)}\sim p(\boldsymbol{\kappa})$
    \State Propagate state:
      $\mathbf{x}_k^{(m)}
      =\mathcal{M}_k(
      \widehat{\mathbf{x}}_{k-1}^{(m)},
      \boldsymbol{\kappa}^{(m)})$
    \For{$j=1,\ldots,J$}
      \State Sample rock-physics context:
        $\boldsymbol{\eta}^{(m,j)}\sim p(\boldsymbol{\eta})$
      \State Sample shot-record noise:
        $\boldsymbol{\epsilon}_k^{(m,j)}
        \sim p(\boldsymbol{\epsilon}_k)$
      \State Simulate observation:
        $\mathbf{y}_k^{(m,j)}
        =\mathcal{H}_k(
        \mathbf{x}_k^{(m)};
        \boldsymbol{\eta}^{(m,j)},
        \boldsymbol{\epsilon}_k^{(m,j)})$
    \EndFor
  \EndFor
  \State \Return $\mathcal{D}_k=
  \left\{
  (\mathbf{x}_k^{(m)},\mathbf{y}_k^{(m,j)},
  \boldsymbol{\eta}^{(m,j)})
  \right\}_{\substack{m=1,\ldots,M\\j=1,\ldots,J}}$
\EndProcedure

\Procedure{Training}{$\mathcal{D}_k$}
  \State \textit{Train the CNF, conditioning network,
  context encoder, and auxiliary regressor}
  \For{each mini-batch $\mathcal{B}\subset\mathcal{D}_k$}
    \For{each triple
    $(\mathbf{x},\mathbf{y},\boldsymbol{\eta})\in\mathcal{B}$}
      \State Encode rock-physics context:
        $\{\mathbf{c}_i\}_{i=1}^{3}
        =g_{\boldsymbol{\xi}}(\boldsymbol{\eta})$
      \State Compute context-modulated summary:
        $\mathbf{h}(\mathbf{y},\boldsymbol{\eta})
        =s_{\boldsymbol{\psi}}
        (\mathbf{y};\{\mathbf{c}_i\}_{i=1}^{3})$
      \State Predict context:
        $\widehat{\boldsymbol{\eta}}
        =r_{\boldsymbol{\zeta}}
        (\mathbf{h}(\mathbf{y},\boldsymbol{\eta}))$
    \EndFor

    \State Compute the conditional-flow loss:
    \State $\quad\mathcal{L}_{\mathrm{flow}}(\mathcal{B})
    =\dfrac{1}{|\mathcal{B}|}
    \displaystyle\sum_{(\mathbf{x},\mathbf{y},\boldsymbol{\eta})
    \in\mathcal{B}}
    \left[
    \tfrac{1}{2}
    \left\|
    f_{\boldsymbol{\phi}}
    (\mathbf{x};\mathbf{h}(\mathbf{y},\boldsymbol{\eta}))
    \right\|_2^2
    -
    \log\left|\det\mathbf{J}_{f_{\boldsymbol{\phi}}}\right|
    \right]$

    \State Compute the variance-normalized auxiliary loss
      $\mathcal{L}_{\mathrm{aux}}(\mathcal{B})$
    \State Update
      $(\boldsymbol{\phi},\boldsymbol{\psi},\boldsymbol{\xi})$
      using $\mathcal{L}_{\mathrm{flow}}$
    \State Update
      $(\boldsymbol{\psi},\boldsymbol{\xi},\boldsymbol{\zeta})$
      using $\lambda_{\mathrm{aux}}\mathcal{L}_{\mathrm{aux}}$
  \EndFor
  \State Discard the training-only auxiliary regressor
  \State \Return $(\widehat{\boldsymbol{\phi}}_k,
  \widehat{\boldsymbol{\psi}}_k,
  \widehat{\boldsymbol{\xi}}_k)$
\EndProcedure

\Procedure{Analysis}{$\mathbf{y}_k^{\mathrm{obs}}, \boldsymbol{\eta}, \mathcal{D}_k, \widehat{\boldsymbol{\phi}}_k, \widehat{\boldsymbol{\psi}}_k, \widehat{\boldsymbol{\xi}}_k$}
  \State Use the fixed $M$ source triples
    $(\mathbf{x}_k^{(\ell)},\mathbf{y}_k^{(\ell)},\boldsymbol{\eta}^{(\ell)})\in\mathcal{D}_k$,
    $\ell=1,\ldots,M$
  \State Encode queried context:
    $\{\mathbf{c}_i\}_{i=1}^{3} = g_{\widehat{\boldsymbol{\xi}}_k}\bigl(\boldsymbol{\eta}\bigr)$
  \State Compute context-modulated observation summary via per-depth FiLM:
    $\mathbf{h}^{\mathrm{obs}} = s_{\widehat{\boldsymbol{\psi}}_k}\bigl(\mathbf{y}_k^{\mathrm{obs}};\, \{\mathbf{c}_i\}_{i=1}^{3}\bigr)$
  \For{$\ell=1,\ldots,M$}
    \State Encode source context:
      $\{\mathbf{c}_i^{(\ell)}\}_{i=1}^{3}
      =g_{\widehat{\boldsymbol{\xi}}_k}(\boldsymbol{\eta}^{(\ell)})$
    \State Compute source summary:
      $\mathbf{h}^{(\ell)}=s_{\widehat{\boldsymbol{\psi}}_k}
      (\mathbf{y}_k^{(\ell)};\{\mathbf{c}_i^{(\ell)}\}_{i=1}^{3})$
    \State Map source triple to its latent code:
      $\mathbf{z}_k^{(\ell)}=f_{\widehat{\boldsymbol{\phi}}_k}
      (\mathbf{x}_k^{(\ell)};\mathbf{h}^{(\ell)})$
    \State Apply the joint-to-conditional transport:
      $\widehat{\mathbf{x}}_k^{(\ell)}(\boldsymbol{\eta}) =
      f_{\widehat{\boldsymbol{\phi}}_k}^{-1}\bigl(\mathbf{z}_k^{(\ell)};\, \mathbf{h}^{\mathrm{obs}}\bigr)$
  \EndFor
  \State \Return $\{\widehat{\mathbf{x}}_k^{(\ell)}(\boldsymbol{\eta})\}_{\ell=1}^M$
\EndProcedure

\end{algorithmic}
\end{algorithm}
\floatstyle{plain}

Relative to the rock-physics-augmented baseline, lines 6--11 of
Algorithm~\ref{alg-sa-ds} retain \(\boldsymbol{\eta}^{(m,j)}\) in every
training triple, lines 17--26 apply FiLM-based context modulation and
optimize the conditional-flow and auxiliary context-regression losses,
and lines 32--40 extend the joint-to-conditional transport (Marzouk et
al. 2017; Gahlot et al. 2025) with context-modulated summaries. Source
latent codes retain their respective simulated observations and
contexts, whereas all inverse evaluations use the same observed data
\(\mathbf{y}_k^{\mathrm{obs}}\) and queried context
\(\boldsymbol{\eta}\), yielding \(M\) samples from one
context-conditional posterior. Sensitivity analysis therefore repeats
only the \textsc{Analysis} procedure with alternative queried contexts
while holding the observed data, source ensemble, and trained parameters
fixed. Detailed network and loss definitions are provided in
\hyperref[sec-network-details]{Appendix B}.

\subsection{Network architecture and context
integration}\label{network-architecture-and-context-integration}

The proposed sensitivity-aware Digital Twin retains the amortized
posterior estimator of the baseline Digital Shadow (Gahlot et al. 2025)
and extends its conditioning network to accept the rock-physics context
\(\boldsymbol{\eta}\) as a second input alongside the seismic
observation \(\mathbf{y}\). The extended estimator has three learned
components: a \textbf{conditioning network} \(s_{\boldsymbol{\psi}}\)
that maps the seismic input to a context-dependent summary tensor, a
\textbf{context encoder} \(g_{\boldsymbol{\xi}}\) that produces
per-component embeddings from \(\boldsymbol{\eta}\), and a
\textbf{conditional normalizing flow (CNF)} \(f_{\boldsymbol{\phi}}\)
that generates posterior samples of the state given the summary.

The conditioning network is a U-Net (Ronneberger, Fischer, and Brox
2015) that compresses the imaged seismic input into a summary tensor
\(\mathbf{h}\) whose spatial coordinates align with those of the
reservoir state. The context encoder maps the three components of
\(\boldsymbol{\eta}=(e,E_k,P_k)\) to embeddings that drive feature-wise
linear modulation (FiLM) (Pérez et al. 2018) at every U-Net depth and at
the summary output. Context therefore affects both the intermediate
features and the final summary \(\mathbf{h}\), while the flow receives
no separate context input.

The conditional normalizing flow conditions on \(\mathbf{h}\)
(Papamakarios et al. 2021; Kruse et al. 2021), and posterior sampling
follows the \(\textsc{Analysis}\) procedure of
Algorithm~\ref{alg-sa-ds}. A training-only auxiliary regressor predicts
\(\boldsymbol{\eta}\) from \(\mathbf{h}\), encouraging the
FiLM-conditioned summary to retain information about the supplied
context; this branch is discarded during analysis. The complete
architecture is shown in Fig.~\ref{fig-architecture} in
\hyperref[sec-network-details]{Appendix B}, which also gives the
sinusoidal context encoding, FiLM equations, auxiliary loss, and
optimization details. Numerical settings are listed in
Table~\ref{tbl-hyperparams} in \hyperref[sec-hyperparams]{Appendix A}.

\subsection{Seismic image-domain representation and angle-dependent
conditioning}\label{seismic-image-domain-representation-and-angle-dependent-conditioning}

The Digital Twin receives imaged seismic data rather than raw shot
records, following the baseline Digital Shadow (Gahlot et al. 2025).
Saturation and pressure perturbations change acoustic properties in
different ways and can therefore produce distinct time-lapse and
angle-dependent seismic responses. The choice of imaging representation
determines which parts of those responses are available to the
conditioning network.

We compare four inputs generated from the same shot records and the same
imperfect background migration-velocity model: RTM, subsurface-offset
CIG, ADCIG, and the combined CIG and ADCIG input, denoted
CIG\(\oplus\)ADCIG. RTM retains the zero-subsurface-offset image. CIGs
retain offset-domain focusing information that can remain informative
when migration-velocity error mispositions or defocuses acoustic energy
in the zero-offset image (Symes 2008; Sava and Vasconcelos 2011; Yin et
al. 2024). ADCIGs are obtained from CIGs by a slant-stack/Radon
transform and expose angle-dependent amplitudes that can help
distinguish saturation- and pressure-induced time-lapse responses (Sava
and Fomel 2003; Biondi and Symes 2004; Landrø 2001; Kumar, Leeuwen, and
Herrmann 2013). The combined representation tests whether focusing and
angle-dependent information are complementary. Imaging definitions and
implementation details are provided in
\hyperref[sec-imaging-details]{Appendix C}.

\section{Synthetic Case Study}\label{sec-case-study}

We evaluate the proposed sensitivity-aware Digital Twin on a controlled
synthetic CO\textsubscript{2} monitoring problem designed to test
sensitivity to rock-physics context and seismic image-domain
representation. The case study uses ensemble flow simulations,
rock-physics-conditioned seismic modeling, and multiple image-domain
representations to assess whether a single amortized posterior estimator
can recover saturation and pressure fields while exposing the effect of
the queried rock-physics context. The Brie-only robust Digital Shadow
experiments of Gahlot and Herrmann (2025) serve as the conceptual
precursor for rock-physics augmentation; here we extend the setup to the
full three-variable rock-physics context
\(\boldsymbol{\eta}=(e,E_k,P_k)\) and evaluate the sensitivity-aware
extension without rerunning the augmentation baseline itself.

\subsection{Compass 2D monitoring
scenario}\label{compass-2d-monitoring-scenario}

We use a 2D synthetic Earth model derived from the Compass model (E.
Jones et al. 2012), a North Sea-based synthetic model used as a test-bed
for CO\textsubscript{2} monitoring workflows. We work on a subset of the
model with reservoir structures suitable for CO\textsubscript{2}
injection, discretized on a \(512 \times 256\) grid with a spatial
resolution of \(6.25 \ \mathrm{m}\). Supercritical CO\textsubscript{2}
is injected at a constant rate of \(0.0500 \ \mathrm{m^3/s}\) at
approximately \(1200 \ \mathrm{m}\) depth, and the sensitivity-aware
Digital Twin is evaluated at one monitoring timestep after 480 days of
injection.

Three prior distributions drive the \textsc{Forecast} step of
Algorithm~\ref{alg-sa-ds}:

\begin{itemize}
\tightlist
\item
  \textbf{Permeability.}
  \(\boldsymbol{\kappa} \sim p(\boldsymbol{\kappa})\) is obtained from a
  probabilistic baseline velocity model inferred by full-waveform
  inversion (Yin et al. 2024) under the assumption of a baseline seismic
  survey conducted before CO\textsubscript{2} injection. Velocity
  samples are converted to permeability samples using the empirical
  transformation of Gahlot et al. (2025).
\item
  \textbf{Rock-physics context.} \(\boldsymbol{\eta} = (e, E_k, P_k)\),
  with \(e \sim \mathcal{U}(1,10)\), \(E_k \sim \mathcal{U}(0.5, 4)\),
  and \(P_k \sim \mathcal{U}(5, 15)\). We use these as broad sensitivity
  ranges rather than calibrated field priors, so that the
  sensitivity-aware Digital Twin is tested across a wide range of
  plausible rock-physics responses.
\item
  \textbf{Seismic noise.} \(\boldsymbol{\epsilon}_k\) is colored
  Gaussian noise added to the shot records. In this study, we use 28 dB
  signal-to-noise ratio.
\end{itemize}

These three priors correspond to distinct sources of uncertainty in the
simulated training ensemble. The permeability prior
\(p(\boldsymbol{\kappa})\) represents reservoir-property uncertainty
about the true subsurface, marginalized during training as in the
baseline Digital Shadow. The rock-physics prior \(p(\boldsymbol{\eta})\)
represents observation-model uncertainty, the epistemic model-form
uncertainty introduced in Section~\ref{sec-background}, retained as an
explicit input to the Digital Twin rather than marginalized. The noise
prior \(p(\boldsymbol{\epsilon}_k)\) represents aleatoric observation
noise added to the shot records at each forecast draw.

\subsection{Multiphase flow
simulations}\label{multiphase-flow-simulations}

Two-phase flow of brine and supercritical CO\textsubscript{2} is
simulated with JutulDarcy.jl (Møyner, Bruer, and Yin 2023) to the
480-day monitoring time. The forecast ensemble at the monitoring
timestep contains \(M=128\) plume-state members, matching the ensemble
size used by the baseline Digital Shadow of Gahlot et al. (2025) and
shown there to provide a computationally tractable ensemble size for
Compass-2D CO\textsubscript{2} monitoring experiments. Each forecast
state \(\mathbf{x}_k^{(m)}\) (\(m=1,\ldots,M\)) contains the
CO\textsubscript{2} saturation field
\(\mathbf{x}_k^{(m)}[S_{\mathrm{CO}_2}]\) and the induced
pressure-perturbation field \(\mathbf{x}_k^{(m)}[\delta p]\) on the same
grid as the reservoir model. For the sensitivity-aware Digital Twin
(Algorithm~\ref{alg-sa-ds}), each forecast member is paired with \(J=5\)
independently drawn rock-physics contexts
\(\boldsymbol{\eta}^{(m,j)}\sim p(\boldsymbol{\eta})\) and noise
realizations, yielding \(M\!\times\!J=128\times5=640\)
state-observation-context triples
\((\mathbf{x}_k^{(m)},\mathbf{y}_k^{(m,j)},\boldsymbol{\eta}^{(m,j)})\).
The rock-physics-augmentation baseline of Gahlot and Herrmann (2025) is
used as a conceptual and methodological reference but is not rerun in
this study.

\subsection{Rock-physics-augmented seismic
simulations}\label{rock-physics-augmented-seismic-simulations}

For each forecast state \(\mathbf{x}_k^{(m)}\), we draw \(J=5\)
rock-physics contexts \(\boldsymbol{\eta}^{(m,j)}\) and apply the
rock-physics operator introduced in equation~\ref{eq-observation}. Brie
mixing (Avseth, Mukerji, and Mavko 2010) models the
saturation-controlled acoustic change parameterized by \(e^{(m,j)}\),
whereas the MacBeth-type pressure-dependent elastic response (MacBeth
2004) is parameterized by \((E_k^{(m,j)},P_k^{(m,j)})\). The resulting
acoustic-property perturbations
\((\Delta\rho_k^{(m,j)},\Delta V_{p,k}^{(m,j)})\) drive time-lapse
seismic modeling and imaging with JUDI.jl (Louboutin et al. 2023; Witte
et al. 2019).

The seismic acquisition uses 200 sources and 8 receivers, a dominant
frequency of 15 Hz, and a recording duration of 1.8 s. The noise
variable \(\boldsymbol{\epsilon}_k\) in equation~\ref{eq-observation} is
added to the simulated time-lapse shot records before imaging, so the
network receives noisy imaged representations.

\subsection{Time-lapse migrated images and
gathers}\label{time-lapse-migrated-images-and-gathers}

Four representations of the time-lapse seismic response are generated
from the same shot records, corresponding to the three individual
representations discussed in Section~\ref{sec-method} plus one
channel-axis concatenation. All four share the same \(512\times256\)
spatial grid with \(6.25\ \mathrm{m}\) spacing in both directions and
use the same background migration-velocity model constructed following
Gahlot et al. (2025).

\begin{itemize}
\tightlist
\item
  \textbf{RTM.} Single-channel time-lapse migrated image with dimensions
  \(512 \times 256\).
\item
  \textbf{CIG.} Multi-channel subsurface-offset common-image gather over
  horizontal subsurface offset \(h \in [-150, +150]\ \mathrm{m}\) with
  sampling \(\Delta h = 6\ \mathrm{m}\), yielding \(N_h = 51\) channels.
\item
  \textbf{ADCIG.} Multi-channel angle-domain common-image gather
  obtained by slant/Radon transform of the subsurface-offset gather over
  aperture angle \(\theta \in [-45, +45]^\circ\) with sampling
  \(\Delta \theta = 1.8^\circ\), yielding \(N_\theta = 51\) channels.
\item
  \textbf{CIG\(\oplus\)ADCIG.} Channel-axis concatenation of 25
  subsampled CIG channels and 25 subsampled ADCIG channels, yielding 50
  channels in total.
\end{itemize}

Each representation is fed into the same conditioning-network
architecture; only the input channel count differs.

\subsection{Network configuration and
training}\label{network-configuration-and-training}

We instantiate the architecture of Section~\ref{sec-method} with
per-variable FiLM heads whose output layers are zero-initialized at
every U-Net depth and at the summary output
(equation~\ref{eq-per-depth-film}), sinusoidal context embedding with
per-variable scales \(t_{\mathrm{scale}}=[10,4,15]\), and a conditional
normalizing flow built with InvertibleNetworks.jl (Orozco et al. 2024).
After shuffling, the \(M\!\times\!J=640\) triples in the dataset
\(\mathcal{D}_k\) of equation~\ref{eq-training-triples} are randomly
split into 608 training triples and 32 validation triples. Training uses
ADAM (Kingma and Ba 2014) with learning rate \(5\times10^{-4}\), batch
size \(16\), and gradient-norm clipping at \(3\) for 240 epochs. The
flow loss updates
\((\boldsymbol{\phi},\boldsymbol{\psi},\boldsymbol{\xi})\), whereas
\(\lambda_{\mathrm{aux}}\mathcal{L}_{\mathrm{aux}}\) updates
\((\boldsymbol{\psi},\boldsymbol{\xi},\boldsymbol{\zeta})\);
Table~\ref{tbl-hyperparams} gives the complete configuration.

For each seismic image-domain representation, we train one
sensitivity-aware Digital Twin with the same architecture,
hyperparameters, and training budget, so performance differences are
attributable to the input representation rather than to network
capacity.

\subsection{Evaluation setup and
metrics}\label{evaluation-setup-and-metrics}

A held-out test ensemble of 8 members is drawn from the same priors and
is not used during training. Every metric is reported separately for
saturation \(\mathbf{x}_k[S_{\mathrm{CO}_2}]\) and pressure perturbation
\(\mathbf{x}_k[\delta p]\).

\begin{itemize}
\tightlist
\item
  \textbf{Posterior mean quality.} SSIM and RMSE of the posterior mean
  against the ground-truth state.
\item
  \textbf{Posterior uncertainty.} Standard deviation of posterior
  samples, reported as a spatial map and summarized by its
  root-mean-square (RMS) value over the computational grid. This summary
  measures posterior concentration; it is not, by itself, a measure of
  posterior accuracy or calibration.
\end{itemize}

For the sensitivity contrast, the correct context
\(\boldsymbol{\eta}^{\star} = (e, E_k, P_k) = (4, 3, 10)\) is the one
used to generate the observed seismic data. The misspecified context
\(\boldsymbol{\eta}^{\times} = (9, 4, 15)\) is a physically plausible
but distinct draw from \(p(\boldsymbol{\eta})\) representing a different
rock-physics regime. We evaluate this contrast using the RTM
representation to isolate the effect of the queried context from the
representation comparison. Comparison across the four seismic
image-domain representations is reserved for the correct-context
experiment in Section~\ref{sec-results}.

\section{Results}\label{sec-results}

The results are organized around the two questions posed in the
introduction: how the trained sensitivity-aware Digital Twin responds to
alternative rock-physics context values within the training
distribution, and whether extended image gathers improve joint
saturation and pressure prediction relative to RTM images. We first
establish a reference posterior under the correct rock-physics context
and evaluate sensitivity to context misspecification. Next, we compare
the four seismic conditioning inputs.

\subsection{Joint saturation and pressure posteriors under the correct
context}\label{joint-saturation-and-pressure-posteriors-under-the-correct-context}

\begin{figure}

\begin{minipage}{\linewidth}

\includegraphics[width=1\textwidth,height=\textheight]{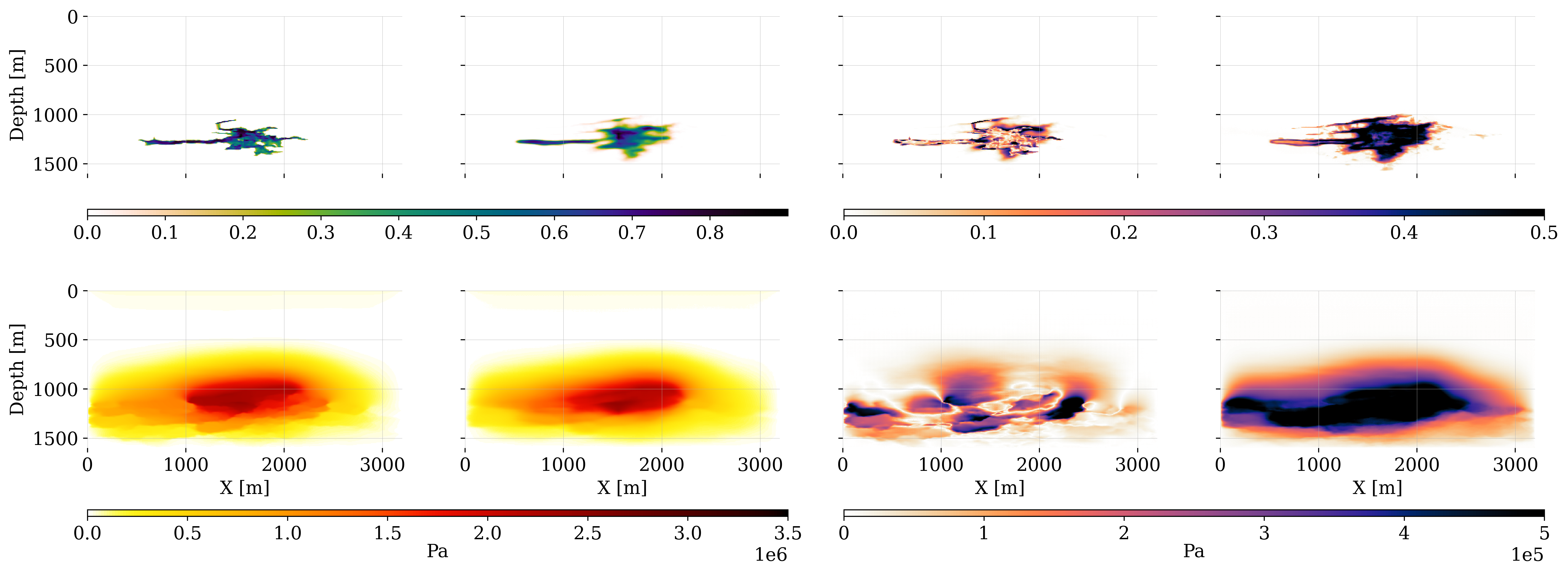}

\end{minipage}%

\caption{\label{fig-rtm-correct-context}RTM-conditioned posterior under
the correct rock-physics context \(\boldsymbol{\eta}^{\star}=(4,3,10)\).
Ground truth, posterior mean, absolute error, and posterior standard
deviation are shown for CO\textsubscript{2} saturation (top) and
pressure perturbation (bottom). SSIM and RMSE quantify agreement between
the posterior mean and ground truth, while the reported uncertainty
summary is the RMS posterior standard deviation over the computational
grid.}

\end{figure}

We first present a representative test case evaluated at the correct
rock-physics context \(\boldsymbol{\eta}^{\star}\). Using the RTM
time-lapse image as the conditioning input gives a reference
configuration that matches the compact seismic representation used in
the baseline Digital Shadow of Gahlot et al. (2025). The posterior mean
and posterior standard deviation are reported for both
CO\textsubscript{2} saturation and pressure perturbation, together with
SSIM and RMSE of the posterior mean
(Fig.~\ref{fig-rtm-correct-context}).

The RTM-conditioned posterior captures the broad plume location, but the
error maps and quantitative metrics show limitations in recovering both
saturation and pressure from the compact zero-offset image. This
motivates the comparison with extended representations that retain
subsurface-offset and angle-dependent information.

This reference case sets up the two comparisons below. The sensitivity
comparison asks whether changing \(\boldsymbol{\eta}\) at fixed observed
data produces context-dependent posterior changes, while the
representation comparison asks whether CIGs and ADCIGs provide more
informative conditioning data than the RTM image.

\subsection{Sensitivity to rock-physics assumptions at
inference}\label{sensitivity-to-rock-physics-assumptions-at-inference}

To test context sensitivity, we hold the observed RTM time-lapse image
fixed and query the same trained network at the correct context
\(\boldsymbol{\eta}^{\star}\) and the deliberately misspecified context
\(\boldsymbol{\eta}^{\times}\) defined in Section~\ref{sec-case-study}.
Because the network weights are fixed and the RTM input is unchanged,
any change in the posterior is attributable to the queried rock-physics
context.

\begin{figure}

\begin{minipage}{\linewidth}

\includegraphics[width=1\textwidth,height=\textheight]{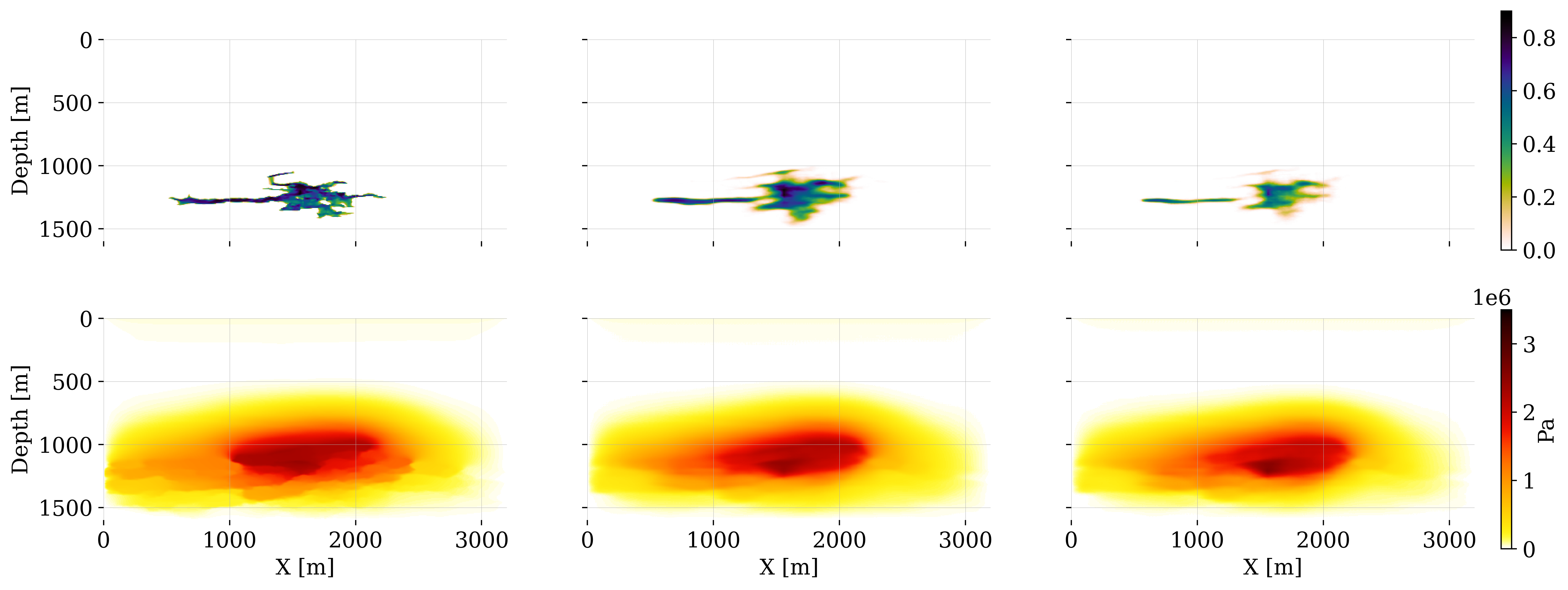}

\end{minipage}%

\caption{\label{fig-sensitivity-correct-vs-wrong}Sensitivity of the
RTM-conditioned posterior to the queried rock-physics context. The
observed RTM time-lapse image and trained network weights are held fixed
while inference is performed using the correct context
\(\boldsymbol{\eta}^{\star}=(4,3,10)\) and the misspecified context
\(\boldsymbol{\eta}^{\times}=(9,4,15)\). Ground truth and posterior
means are shown for CO\textsubscript{2} saturation (top) and pressure
perturbation (bottom). Differences between the two posterior estimates
therefore arise solely from the supplied rock-physics context.}

\end{figure}

The expected diagnostic is not merely that the posterior mean changes,
but that the change is coherent with the rock-physics mismatch. Under
\(\boldsymbol{\eta}^{\times}\), the posterior should either shift toward
a plume state compatible with the misspecified seismic response or
express increased uncertainty in regions where the observation can no
longer be explained confidently
(Fig.~\ref{fig-sensitivity-correct-vs-wrong}).

\begin{longtable}[]{@{}lcccc@{}}
\caption{Correct- and misspecified-context metrics for the
representative RTM-conditioned test case in
Fig.~\ref{fig-sensitivity-correct-vs-wrong}. Saturation RMSE and RMS
posterior standard deviation are reported as fractions; pressure values
are reported in MPa.}\label{tbl-context-sensitivity}\tabularnewline
\toprule\noalign{}
State & Queried context & SSIM & RMSE & RMS posterior std. \\
\midrule\noalign{}
\endfirsthead
\toprule\noalign{}
State & Queried context & SSIM & RMSE & RMS posterior std. \\
\midrule\noalign{}
\endhead
\bottomrule\noalign{}
\endlastfoot
Saturation & Correct & 0.9376 & 0.0556 & 0.0469 \\
Saturation & Misspecified & 0.9437 & 0.0627 & 0.0397 \\
Pressure & Correct & 0.6667 & 0.1132 & 0.1021 \\
Pressure & Misspecified & 0.5100 & 0.1505 & 0.0996 \\
\end{longtable}

Querying the network with the correct context produces lower
posterior-mean RMSE for both state variables. Under the misspecified
context, saturation RMSE increases from 0.0556 to 0.0627 even though its
SSIM increases slightly from 0.9376 to 0.9437. Pressure SSIM decreases
from 0.6667 to 0.5100, while pressure RMSE increases from 0.1132 MPa to
0.1505 MPa (Table~\ref{tbl-context-sensitivity}). The RMS posterior
standard deviation nevertheless decreases for both state variables. For
this test case, the misspecified context therefore produces narrower but
less accurate conditional posteriors, showing that posterior spread
alone does not diagnose context misspecification.

\subsection{Effect of seismic image-domain representation on joint
prediction}\label{effect-of-seismic-image-domain-representation-on-joint-prediction}

We next hold the rock-physics context fixed at
\(\boldsymbol{\eta}^{\star}\) and compare the four conditioning inputs
generated in Section~\ref{sec-case-study}: RTM, CIG, ADCIG, and
CIG\(\oplus\)ADCIG. This comparison isolates the effect of the seismic
image-domain representation because all networks use the same
architecture, training objective, and training budget, differing only in
the conditioning input channels.

\begin{figure}

\centering{

\includegraphics[width=1\textwidth,height=\textheight]{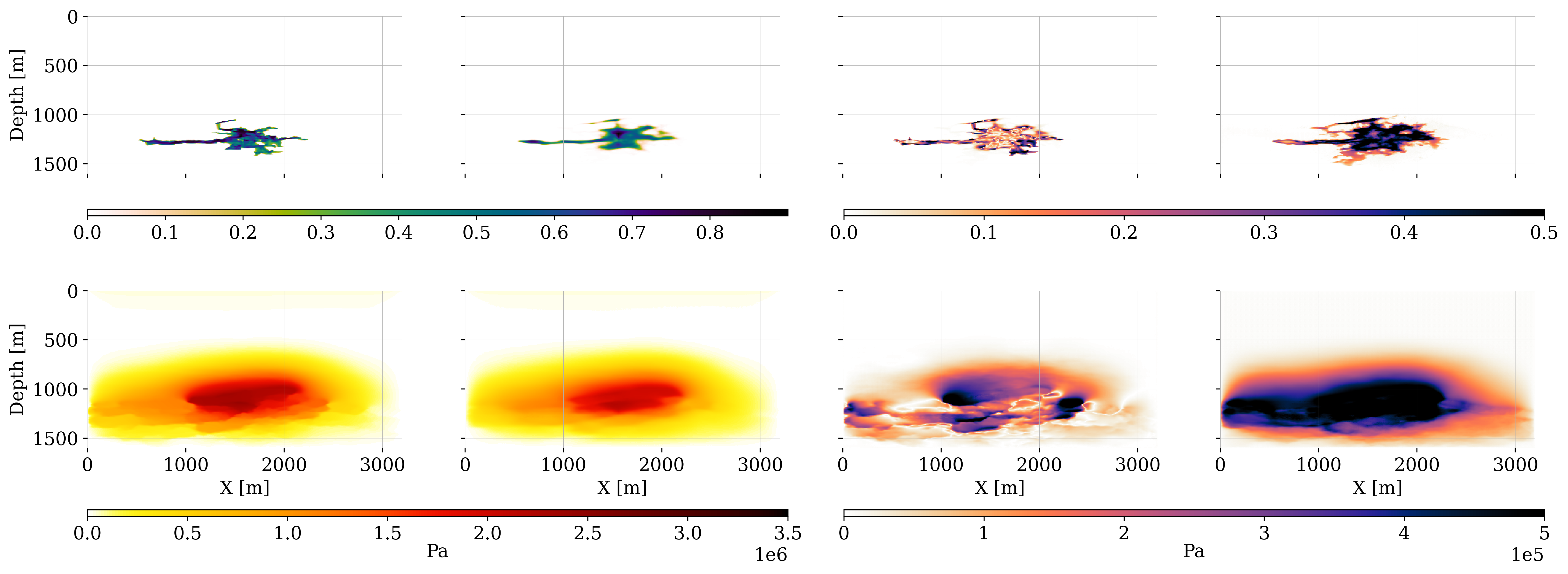}

}

\caption{\label{fig-cigadcig-correct-context}Posterior for the combined
CIG\(\oplus\)ADCIG conditioning input at the correct rock-physics
context \(\boldsymbol{\eta}^{\star}\), shown in the same layout as
Fig.~\ref{fig-rtm-correct-context} for direct comparison. Top row:
CO\textsubscript{2} saturation. Bottom row: pressure perturbation. From
left to right, the columns show the ground truth, posterior mean,
absolute error of the posterior mean, and posterior standard deviation.
Per-representation SSIM, RMSE, and gridwise RMS
posterior-standard-deviation values for RTM, CIG, ADCIG, and
CIG\(\oplus\)ADCIG are reported in
Table~\ref{tbl-representation-saturation} and
Table~\ref{tbl-representation-pressure}.}

\end{figure}

The main comparison is between the RTM image and the combined
CIG\(\oplus\)ADCIG representation. CIGs test whether retaining
subsurface-offset focusing information improves robustness to the
migration background model, while ADCIGs test whether angle-dependent
amplitudes improve the separation of saturation and pressure effects.
The combined representation tests whether these two sources of
information are complementary. The resulting CIG\(\oplus\)ADCIG
posterior is shown in Fig.~\ref{fig-cigadcig-correct-context} using the
same layout as the RTM reference in Fig.~\ref{fig-rtm-correct-context}.

\clearpage

Quantitatively, all three extended representations improve on RTM in
posterior-mean SSIM and RMSE for both state fields, although the
differences among the extended representations are small for saturation.
Table~\ref{tbl-representation-saturation} reports the metrics for
CO\textsubscript{2} saturation, and
Table~\ref{tbl-representation-pressure} reports those for pressure
perturbation. Saturation is dimensionless and reported as a fraction.
For saturation, RTM achieves a posterior-mean SSIM of 0.9376, while the
combined CIG\(\oplus\)ADCIG input gives the highest SSIM (0.9578) and
lowest RMSE (0.0481). The three extended representations have similar
RMS posterior standard deviations (0.0310--0.0311). For pressure, the
combined representation increases SSIM from 0.6667 for RTM to 0.7943 and
reduces RMSE from 0.1132 MPa to 0.0884 MPa. Its RMS posterior standard
deviation is 0.0718 MPa, compared with 0.1021 MPa for RTM, indicating a
more concentrated posterior but not, by itself, better calibration.

\begin{longtable}[]{@{}
  >{\raggedright\arraybackslash}p{(\columnwidth - 6\tabcolsep) * \real{0.1667}}
  >{\centering\arraybackslash}p{(\columnwidth - 6\tabcolsep) * \real{0.2778}}
  >{\centering\arraybackslash}p{(\columnwidth - 6\tabcolsep) * \real{0.2778}}
  >{\centering\arraybackslash}p{(\columnwidth - 6\tabcolsep) * \real{0.2778}}@{}}
\caption{Comparison of CO\textsubscript{2} saturation estimates at fixed
rock-physics context \(\boldsymbol{\eta}^{\star}\). Posterior-mean SSIM
(\(\uparrow\)), RMSE in saturation fraction (\(\downarrow\)), and
gridwise RMS posterior standard deviation in saturation fraction are
reported for the four seismic image-domain representations. The best
posterior-mean SSIM and RMSE values are shown in
bold.}\label{tbl-representation-saturation}\tabularnewline
\toprule\noalign{}
\begin{minipage}[b]{\linewidth}\raggedright
Representation
\end{minipage} & \begin{minipage}[b]{\linewidth}\centering
SSIM (\(\uparrow\))
\end{minipage} & \begin{minipage}[b]{\linewidth}\centering
RMSE (fraction, \(\downarrow\))
\end{minipage} & \begin{minipage}[b]{\linewidth}\centering
RMS posterior std. (fraction)
\end{minipage} \\
\midrule\noalign{}
\endfirsthead
\toprule\noalign{}
\begin{minipage}[b]{\linewidth}\raggedright
Representation
\end{minipage} & \begin{minipage}[b]{\linewidth}\centering
SSIM (\(\uparrow\))
\end{minipage} & \begin{minipage}[b]{\linewidth}\centering
RMSE (fraction, \(\downarrow\))
\end{minipage} & \begin{minipage}[b]{\linewidth}\centering
RMS posterior std. (fraction)
\end{minipage} \\
\midrule\noalign{}
\endhead
\bottomrule\noalign{}
\endlastfoot
RTM & 0.9376 & 0.0556 & 0.0469 \\
CIG & 0.9544 & 0.0489 & 0.0311 \\
ADCIG & 0.9555 & 0.0484 & 0.0311 \\
CIG\(\oplus\)ADCIG & \textbf{0.9578} & \textbf{0.0481} & 0.0310 \\
\end{longtable}

\begin{longtable}[]{@{}
  >{\raggedright\arraybackslash}p{(\columnwidth - 6\tabcolsep) * \real{0.1667}}
  >{\centering\arraybackslash}p{(\columnwidth - 6\tabcolsep) * \real{0.2778}}
  >{\centering\arraybackslash}p{(\columnwidth - 6\tabcolsep) * \real{0.2778}}
  >{\centering\arraybackslash}p{(\columnwidth - 6\tabcolsep) * \real{0.2778}}@{}}
\caption{Comparison of pressure-perturbation estimates at fixed
rock-physics context \(\boldsymbol{\eta}^{\star}\). Posterior-mean SSIM
(\(\uparrow\)), RMSE in MPa (\(\downarrow\)), and gridwise RMS posterior
standard deviation in MPa are reported for the four seismic image-domain
representations. The best posterior-mean SSIM and RMSE values are shown
in bold.}\label{tbl-representation-pressure}\tabularnewline
\toprule\noalign{}
\begin{minipage}[b]{\linewidth}\raggedright
Representation
\end{minipage} & \begin{minipage}[b]{\linewidth}\centering
SSIM (\(\uparrow\))
\end{minipage} & \begin{minipage}[b]{\linewidth}\centering
RMSE (MPa, \(\downarrow\))
\end{minipage} & \begin{minipage}[b]{\linewidth}\centering
RMS posterior std. (MPa)
\end{minipage} \\
\midrule\noalign{}
\endfirsthead
\toprule\noalign{}
\begin{minipage}[b]{\linewidth}\raggedright
Representation
\end{minipage} & \begin{minipage}[b]{\linewidth}\centering
SSIM (\(\uparrow\))
\end{minipage} & \begin{minipage}[b]{\linewidth}\centering
RMSE (MPa, \(\downarrow\))
\end{minipage} & \begin{minipage}[b]{\linewidth}\centering
RMS posterior std. (MPa)
\end{minipage} \\
\midrule\noalign{}
\endhead
\bottomrule\noalign{}
\endlastfoot
RTM & 0.6667 & 0.1132 & 0.1021 \\
CIG & 0.7349 & 0.1107 & 0.0768 \\
ADCIG & 0.7711 & 0.1046 & 0.0742 \\
CIG\(\oplus\)ADCIG & \textbf{0.7943} & \textbf{0.0884} & 0.0718 \\
\end{longtable}

The quantitative comparison shows that the extended representations
provide their clearest advantage for pressure. For saturation, CIG,
ADCIG, and CIG\(\oplus\)ADCIG perform similarly, with the combined
representation giving the highest SSIM and lowest RMSE. For pressure,
ADCIG improves more strongly than CIG, consistent with angle-dependent
amplitudes helping distinguish saturation- and pressure-induced seismic
responses. Combining CIG and ADCIG gives the highest pressure SSIM, the
lowest pressure RMSE, and the lowest pressure RMS posterior standard
deviation. The combined result indicates that the offset- and
angle-domain representations provide complementary information,
particularly for pressure estimation.

\section{Discussion}\label{sec-discussion}

The results in Section~\ref{sec-results} support two claims. First,
rock-physics uncertainty can be recast from a nuisance variable to be
marginalized into an explicit conditioning input, and the resulting
posterior remains context-sensitive at inference time. Second, the
choice of seismic image-domain representation controls how much plume-
and pressure-informative wavefield structure is exposed to the summary
network, with extended imaging outputs (CIG and ADCIG) preserving
information that RTM discards under an imperfect migration-velocity
model. The representation gain is substantially larger for pressure:
relative to RTM, CIG\(\oplus\)ADCIG increases pressure SSIM by 0.1276
(19.1\%), compared with an increase of 0.0202 (2.2\%) for saturation.
This asymmetry is consistent with the cancellation locus in
Fig.~\ref{fig-rockphysics-sensitivity}, where different
saturation--pressure states can produce similar changes in P-wave
velocity; the angle-dependent information in ADCIGs may help distinguish
such states. Although the experiments presented here are
two-dimensional, the formulation and network operations extend directly
to three dimensions, as demonstrated for the underlying Digital Shadow
architecture by Gahlot et al. (2025).

The robustness examined in these experiments concerns rock-physics
contexts represented during training and does not address forward-model
errors outside that range. Amortization is specific to the fixed Compass
injection site and acquisition geometry: the network is trained across
simulated plume states and rock-physics contexts for this setting, not
across arbitrary injection sites. Querying this family of
context-conditional posteriors supports structured what-if analyses and
could also be combined with a forward-data residual to rank candidate
rock-physics models by their consistency with the observed data.
Developing and validating such joint state-context selection is beyond
the scope of the present experiments.

As a data-space diagnostic relevant to such context ranking, the oracle
forward-sensitivity analysis in
\hyperref[sec-oracle-sensitivity]{Appendix D} evaluates residual
sensitivity while holding the plume state fixed at its ground-truth
value. The analysis shows that the seismic data are less sensitive to
the Brie exponent than to the MacBeth pressure parameters; it
characterizes the relative resolution available for ranking candidate
contexts, rather than providing an operational context estimator.

\section{Limitations and Future Work}\label{sec-limitations}

The study reported here is deliberately narrow in three respects. First,
the rock-physics augmentation is confined to a Brie saturation-mixing
exponent and a two-parameter MacBeth pressure-sensitivity family.
Although the Brie exponent range \(e \in [1, 10]\) spans much of the
saturation-mixing envelope, from the patchy (Voigt-like) limit at
\(e = 1\) to the gas-drained limit at large \(e\), other rock-physics
families such as stress-dependent modulus models (e.g., Hertz--Mindlin)
are not considered in the present experiments. Second, the numerical
experiments use the 2D Compass model. A matched 3D
state-observation-context data set has not yet been generated for this
study, so the sensitivity-aware configuration has not been evaluated in
3D. Third, the forward model does not include an explicit geomechanical
simulator, and therefore does not represent stress redistribution or
fracture-related effects on the seismic response.

Future work will proceed along these directions. Additional rock-physics
families can be represented as context components because the FiLM-based
conditioning does not depend on the specific parameterization of
\(\boldsymbol{\eta}\). A 3D sensitivity-aware study would require
generating matched context-augmented simulations rather than changing
the inference formulation; the baseline 3D Digital Shadow results
indicate that this extension may remain feasible with a relatively small
training ensemble (Gahlot et al. 2025). More generally, when simulations
of an additional physical effect are available, that effect can be
incorporated by regenerating the training set and supplying its
controlling variables as additional context inputs, without changing the
inference architecture.

\section{Conclusions}\label{sec-conclusions}

Accounting for permeability and rock-physics uncertainty is central to
amortized CO\textsubscript{2} plume inference from time-lapse seismic
monitoring of geological carbon storage. By treating rock-physics
parameters as conditioning inputs rather than marginalized nuisance
variables, the sensitivity-aware Digital Twin developed in this paper
allows the posterior to be evaluated at alternative rock-physics context
values within the training distribution without retraining. A single
amortized network represents the corresponding family of
context-conditional posteriors. The framework accepts four
imaged-seismic conditioning inputs: reverse-time migrated (RTM) images,
subsurface-offset common-image gathers (CIGs), angle-domain common-image
gathers (ADCIGs), and the combined CIG\(\oplus\)ADCIG representation.
Relative to RTM, the combined representation increases the structural
similarity index (SSIM) from 0.6667 to 0.7943 for pressure and from
0.9376 to 0.9578 for saturation, with the larger gain occurring for
pressure; it also yields lower root-mean-square error (RMSE) and more
concentrated posteriors for both fields. These results demonstrate the
value of explicit rock-physics conditioning and extended image-domain
representations for estimating posterior saturation and pressure in the
synthetic Compass-2D experiment. The framework can incorporate
additional physical effects without changing the inference architecture
when those effects can be simulated and represented by additional
context variables during training.

\section*{Acknowledgements}\label{acknowledgements}

This research was carried out with the support of the Georgia Research
Alliance, the partners of the ML4Seismic Center, and in part by the U.S.
National Science Foundation grant OAC 2203821. The manuscript's language
and organization were reviewed with assistance from OpenAI Codex and
Anthropic Claude; all technical content, results, and conclusions are
the authors'. The authors declare no conflicts of interest.

\section*{Data Availability}\label{data-availability}

The code implementing the sensitivity-aware Digital Twin, including the
training and evaluation scripts used to produce the results in this
paper, will be made available at
\url{https://github.com/slimgroup/SensitivityAwareDT.jl}. The associated
dataset and supporting artifacts will be archived on Zenodo at
\url{https://doi.org/10.5281/zenodo.23849608} and made publicly
available with the final manuscript.

\section*{References}\label{references}
\addcontentsline{toc}{section}{References}

\phantomsection\label{refs}

\setcounter{section}{0}
\renewcommand{\thesection}{\Alph{section}}

\section*{Appendices}\label{appendices}
\addcontentsline{toc}{section}{Appendices}

\setcounter{table}{0}
\renewcommand{\thetable}{A\arabic{table}}
\setcounter{figure}{0}
\renewcommand{\thefigure}{A\arabic{figure}}
\setcounter{equation}{0}
\renewcommand{\theequation}{A\arabic{equation}}

\subsection*{Appendix A: Hyperparameters and training
configuration}\label{sec-hyperparams}
\addcontentsline{toc}{subsection}{Appendix A: Hyperparameters and
training configuration}

Table~\ref{tbl-hyperparams} lists the hyperparameters used to train the
sensitivity-aware Digital Twin. The same values are used across all four
seismic image-domain representations: reverse-time migrated (RTM)
images, subsurface-offset common-image gathers (CIGs), angle-domain
common-image gathers (ADCIGs), and the combined CIG\(\oplus\)ADCIG
representation. Only the numbers of input and summary channels depend on
the representation.

\begin{longtable}[]{@{}
  >{\raggedright\arraybackslash}p{(\columnwidth - 4\tabcolsep) * \real{0.3333}}
  >{\raggedright\arraybackslash}p{(\columnwidth - 4\tabcolsep) * \real{0.3333}}
  >{\raggedright\arraybackslash}p{(\columnwidth - 4\tabcolsep) * \real{0.3333}}@{}}
\caption{Hyperparameters for the sensitivity-aware Digital Twin. Values
are shared across all four seismic image-domain representations unless
indicated otherwise.}\label{tbl-hyperparams}\tabularnewline
\toprule\noalign{}
\begin{minipage}[b]{\linewidth}\raggedright
Group
\end{minipage} & \begin{minipage}[b]{\linewidth}\raggedright
Hyperparameter
\end{minipage} & \begin{minipage}[b]{\linewidth}\raggedright
Value
\end{minipage} \\
\midrule\noalign{}
\endfirsthead
\toprule\noalign{}
\begin{minipage}[b]{\linewidth}\raggedright
Group
\end{minipage} & \begin{minipage}[b]{\linewidth}\raggedright
Hyperparameter
\end{minipage} & \begin{minipage}[b]{\linewidth}\raggedright
Value
\end{minipage} \\
\midrule\noalign{}
\endhead
\bottomrule\noalign{}
\endlastfoot
\textbf{Conditional flow} \(f_{\boldsymbol{\phi}}\) & multiscale levels
\(L\) & \(4\) \\
& coupling layers per level \(K\) & \(9\) \\
& hidden channels per coupling layer & \(64\) \\
& implementation & Conditional Glow architecture implemented with
InvertibleNetworks.jl (Orozco et al. 2024) \\
\textbf{Summary U-Net} \(s_{\boldsymbol{\psi}}\) & depth & \(4\) \\
& deepest feature channels & \(128\) \\
& input channels (RTM) & \(1\) \\
& input channels (CIG, ADCIG) & \(51\) \\
& input channels (CIG\(\oplus\)ADCIG) & \(50\) (\(25+25\) subsampled
channels) \\
& summary channels & \(1\) (RTM) or \(3\) (CIG, ADCIG,
CIG\(\oplus\)ADCIG) \\
\textbf{Context encoder} \(g_{\boldsymbol{\xi}}\) & sinusoidal embedding
dimension & \(64\) \\
& context variables & \(3\): \((e,E_k,P_k)\) \\
& per-variable scaling & \((10,4,15)\) \\
& shared MLP & two-layer, Swish activation, output width \(64\) \\
\textbf{Per-depth FiLM heads} & heads per depth and context variable &
\(2\) (scale and shift) \\
& per-variable head & linear map
\(\mathbb{R}^{64}\!\to\!\mathbb{R}^{C_d}\) \\
& initialization & output layers zero-initialized (identity FiLM at
initialization) \\
\textbf{Summary-output FiLM heads} & sinusoidal embedding dimension &
\(32\) \\
& maximum embedding period & \(1\) \\
& per-variable head &
\(\mathrm{Dense}(32\!\to\!64,\mathrm{ReLU})\!\to\!\mathrm{Dense}(64\!\to\!C_h)\) \\
& initialization & final dense layers zero-initialized (identity FiLM at
initialization) \\
\textbf{Auxiliary regressor} \(r_{\boldsymbol{\zeta}}\) & convolutional
stack & three \(3\!\times\!3\) convolutions with stride \(2\) and ReLU;
channels \(n_{\mathrm{in}}\!\to\!16\!\to\!32\!\to\!32\) \\
& pooling & global average pooling \\
& MLP &
\(\mathrm{Dense}(32\!\to\!64,\mathrm{ReLU})\!\to\!\mathrm{Dense}(64\!\to\!3)\) \\
& loss weight \(\lambda_{\mathrm{aux}}\) & \(3\) \\
\textbf{Rock-physics priors} & Brie exponent \(e\) &
\(\mathcal{U}(1,10)\) \\
& pressure sensitivity \(E_k\) & \(\mathcal{U}(0.5,4)\) \\
& characteristic pressure \(P_k\) &
\(\mathcal{U}(5,15)\ \mathrm{MPa}\) \\
\textbf{Training} & ensemble size \(M\) & \(128\) \\
& context-noise draws per state \(J\) & \(5\) \\
& training/validation split & \(608/32\) of \(M\!\times\!J=640\)
triples \\
& batch size & \(16\) \\
& epochs & \(240\) \\
& optimizer & ADAM (Kingma and Ba 2014) \\
& learning rate for both updates & \(5\!\times\!10^{-4}\) \\
& gradient-norm clipping & \(3\) \\
& state-input noise magnitude & gradually reduced from \(0.1\) to
\(0.005\) following the data-mollification strategy of Tran et al.
(2023) and the baseline Digital Shadow (Gahlot et al. 2025) \\
& spatial augmentation & independent random horizontal and vertical
flips, each with probability \(0.5\) \\
\end{longtable}

\setcounter{table}{0}
\renewcommand{\thetable}{B\arabic{table}}
\setcounter{figure}{0}
\renewcommand{\thefigure}{B\arabic{figure}}
\setcounter{equation}{0}
\renewcommand{\theequation}{B\arabic{equation}}

\subsection*{Appendix B: Network and loss
details}\label{sec-network-details}
\addcontentsline{toc}{subsection}{Appendix B: Network and loss details}

\begin{figure}

\begin{minipage}{\linewidth}

\includegraphics[width=1\textwidth,height=\textheight]{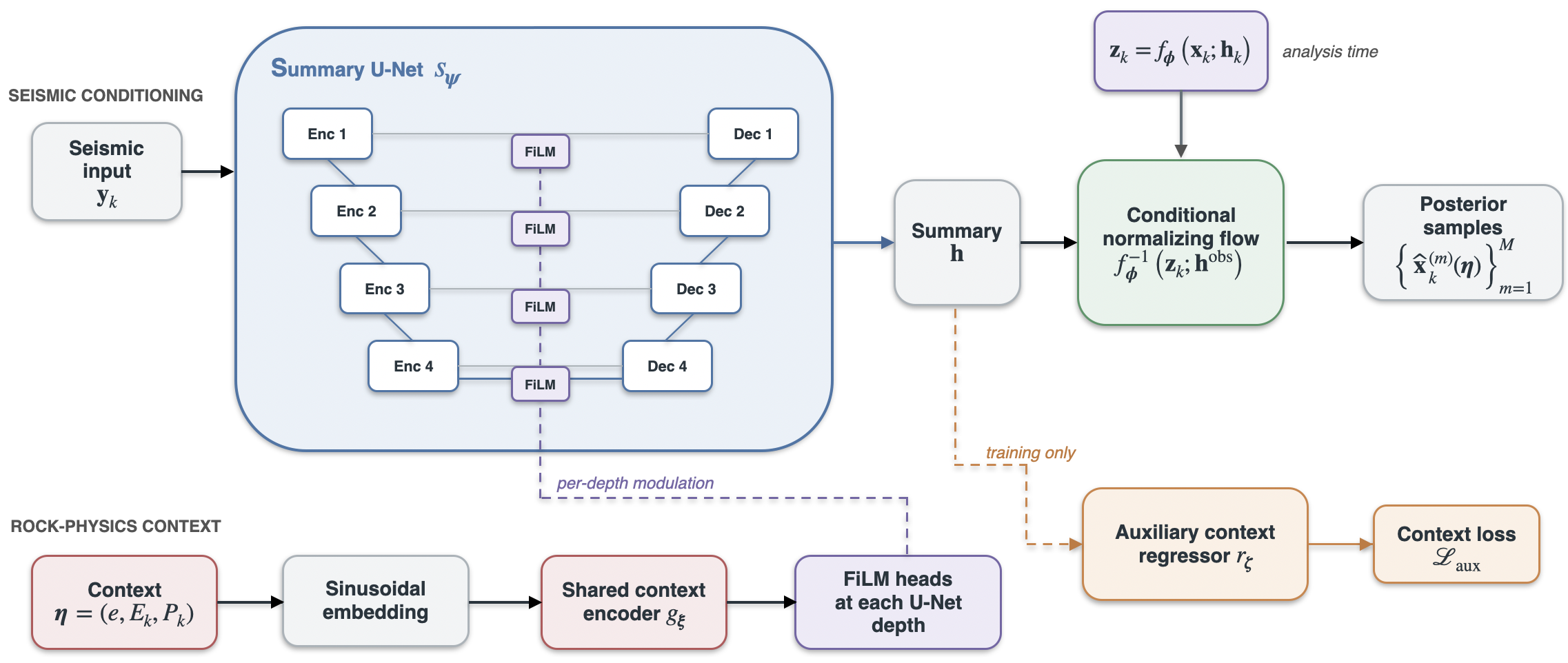}

\end{minipage}%

\caption{\label{fig-architecture}Schematic of the sensitivity-aware
Digital Twin. The seismic input is processed by a summary U-Net, while
the rock-physics context \(\boldsymbol{\eta}=(e,E_k,P_k)\) is
sinusoidally embedded and encoded to drive FiLM modulation at every
U-Net depth. The resulting context-modulated summary \(\mathbf{h}\)
conditions the normalizing flow. During training only, an auxiliary
regressor predicts \(\boldsymbol{\eta}\) from \(\mathbf{h}\) using the
variance-normalized loss in equation~\ref{eq-aux-loss}; this branch is
discarded during analysis. The schematic layout was informed by
generative-AI assistance and revised by the authors.}

\end{figure}

This appendix provides the architecture and loss definitions summarized
in Section~\ref{sec-method}. Fig.~\ref{fig-architecture} gives an
overview of the conditioning, flow, and training-only auxiliary
branches; the equations below specify the context modulation and
auxiliary objective.

The context encoder applies a sinusoidal position embedding (Ho, Jain,
and Abbeel 2020) to each component \(\eta_i\) of
\(\boldsymbol{\eta}=(e,E_k,P_k)\) and passes the result through a shared
MLP to obtain \(\mathbf{c}_i=g_{\boldsymbol{\xi}}(\eta_i)\). The
sinusoidal lift gives the MLP access to a multiscale representation of
each scalar context variable (Rahaman et al. 2019; Tancik et al. 2020).

At every U-Net depth \(d\), per-variable FiLM heads \(a_i^d\) and
\(b_i^d\) produce channel-wise scale and shift contributions,

\[
\boldsymbol{\gamma}^d(\boldsymbol{\eta})
=\mathbf{1}+\sum_{i=1}^{3}a_i^d(\mathbf{c}_i),
\qquad
\boldsymbol{\beta}^d(\boldsymbol{\eta})
=\sum_{i=1}^{3}b_i^d(\mathbf{c}_i).
\]

For an intermediate U-Net feature tensor \(\mathbf{f}^d\), the
modulation is

\begin{equation}\phantomsection\label{eq-per-depth-film}{
\widetilde{\mathbf{f}}^d
=
\boldsymbol{\gamma}^d(\boldsymbol{\eta})\odot\mathbf{f}^d
+\boldsymbol{\beta}^d(\boldsymbol{\eta}),
}\end{equation}

where the channel-wise vectors are broadcast across spatial dimensions.
The final layers of the FiLM heads are zero-initialized, giving
\((\boldsymbol{\gamma}^d,\boldsymbol{\beta}^d)=(\mathbf{1},\mathbf{0})\)
at initialization. The conditioning network therefore initially reduces
to the context-blind U-Net of Gahlot et al. (2025), and context
dependence is learned from the training triples in
equation~\ref{eq-training-triples}.

An additional FiLM transformation is applied to the U-Net output before
it is passed to the conditional flow as the summary \(\mathbf{h}\). This
transformation uses separate 32-dimensional sinusoidal embeddings and
per-variable scale and shift heads. The three scale contributions and
the three shift contributions are averaged, respectively, before
applying the channel-wise affine transformation. Zero initialization of
the final dense layer in every output-side head makes this
transformation the identity at initialization. Thus, context modulates
both the intermediate U-Net features and the final summary, while the
flow receives no separate context input.

\subsubsection*{Auxiliary context-regression loss}\label{sec-aux-loss}

The training-only auxiliary regressor \(r_{\boldsymbol{\zeta}}\)
predicts \(\boldsymbol{\eta}\) from the summary \(\mathbf{h}\). It
contains three \(3\times3\) convolutions with stride two, global average
pooling, and a two-layer MLP; exact dimensions are listed in
Table~\ref{tbl-hyperparams}. For a mini-batch \(\mathcal{B}\), its
variance-normalized loss is

\begin{equation}\phantomsection\label{eq-aux-loss}{
\mathcal{L}_{\mathrm{aux}}
(\boldsymbol{\psi},\boldsymbol{\xi},\boldsymbol{\zeta})
=
\frac{1}{|\mathcal{B}|}
\sum_{n=1}^{|\mathcal{B}|}
\frac{1}{3}
\sum_{i=1}^{3}
\frac{
\left(\widehat{\eta}_i^{(n)}-\eta_i^{(n)}\right)^2
}{
\widehat{\operatorname{Var}}_{\mathrm{train}}(\eta_i)
}.
}\end{equation}

The normalization gives each context variable comparable influence
despite their different prior ranges. For compact notation, the combined
training loss is

\begin{equation}\phantomsection\label{eq-total-loss}{
\mathcal{L}
=
\mathcal{L}_{\mathrm{flow}}
+\lambda_{\mathrm{aux}}\mathcal{L}_{\mathrm{aux}},
}\end{equation}

with \(\lambda_{\mathrm{aux}}=3\). In implementation, each mini-batch
uses separate updates: \(\mathcal{L}_{\mathrm{flow}}\) updates
\((\boldsymbol{\phi},\boldsymbol{\psi},\boldsymbol{\xi})\), whereas
\(\lambda_{\mathrm{aux}}\mathcal{L}_{\mathrm{aux}}\) updates
\((\boldsymbol{\psi},\boldsymbol{\xi},\boldsymbol{\zeta})\). The
auxiliary branch is discarded after training. This follows the general
use of auxiliary prediction to encourage informative learned
representations (Doersch, Gupta, and Efros 2015; Chen et al. 2016).

\setcounter{table}{0}
\renewcommand{\thetable}{C\arabic{table}}
\setcounter{figure}{0}
\renewcommand{\thefigure}{C\arabic{figure}}
\setcounter{equation}{0}
\renewcommand{\theequation}{C\arabic{equation}}

\subsection*{Appendix C: Imaging details}\label{sec-imaging-details}
\addcontentsline{toc}{subsection}{Appendix C: Imaging details}

All representations are generated from the same set of noisy time-lapse
shot records using a common, imperfect background migration-velocity
model. The model is not updated separately for each representation, so
the comparison isolates the information retained by the imaging output
rather than differences in velocity-model refinement.

The RTM input is the zero-subsurface-offset section of the extended
image (Sava and Vasconcelos 2011). It is formed by applying the
inverse-scattering imaging condition (ISIC) (Whitmore and Crawley 2012;
Op 't Root, Stolk, and de Hoop 2012) directly to the time-lapse
shot-record difference, following Gahlot et al. (2025).
Migration-velocity error can misposition or defocus plume-induced energy
in this compact image (Lumley 2010).

The subsurface-offset CIG applies the same ISIC in extended form and
retains a horizontal-offset axis \(h\). Under an accurate background
model, plume energy focuses near \(h=0\); under velocity error, energy
spreads along \(h\) rather than being removed by extraction of the
zero-offset image (Symes 2008; Rickett and Sava 2002; Stolk, de Hoop,
and Symes 2009). Although the rock-physics model updates both \(V_p\)
and density, the imaging operator holds density fixed. The resulting
image is therefore interpreted as an impedance-response proxy through
the velocity contribution, not as a full elastic AVA inversion.

The ADCIG is obtained from the CIG by a slant-stack/Radon transform from
subsurface offset \(h\) to aperture angle \(\theta\) (Sava and Fomel
2003; Biondi and Symes 2004; Mahmoudian and Margrave 2009); no separate
imaging condition is applied. Angle bins expose variation associated
with different aperture angles. Since saturation and pressure perturb
\(V_p\), density, and impedance in different proportions under
equation~\ref{eq-observation}, their angle-dependent responses can
differ even when their zero-offset responses are similar (Landrø 2001;
Kumar, Leeuwen, and Herrmann 2013; Meadows 2001).

RTM is supplied as one channel, while CIG and ADCIG channels correspond
to sampled offsets and angles. CIG\(\oplus\)ADCIG concatenates the two
channel stacks. For all representations, the summary network produces
the same spatial summary geometry; only its number of input and output
channels changes. The ranges and channel counts used in the experiments
are reported in Section~\ref{sec-case-study} and
Table~\ref{tbl-hyperparams}.

\setcounter{table}{0}
\renewcommand{\thetable}{D\arabic{table}}
\setcounter{figure}{0}
\renewcommand{\thefigure}{D\arabic{figure}}
\setcounter{equation}{0}
\renewcommand{\theequation}{D\arabic{equation}}

\subsection*{Appendix D: Oracle sensitivity to rock-physics
context}\label{sec-oracle-sensitivity}
\addcontentsline{toc}{subsection}{Appendix D: Oracle sensitivity to
rock-physics context}

As a complementary data-space diagnostic, we evaluate how strongly the
eight-shot seismic data respond to each component of the rock-physics
context independently of the inference network. In this oracle
one-at-a-time sensitivity analysis, the saturation and pressure fields
are fixed at their ground-truth values. One component of
\(\boldsymbol{\eta}\) is varied over its prior range while the other two
are fixed at \(\boldsymbol{\eta}^{\star}\). We compute the mean per-shot
squared residual

\begin{equation}\phantomsection\label{eq-oracle-context-residual}{
\mathcal{R}_{\mathrm{oracle}}(\boldsymbol{\eta})
=
\frac{1}{N_s}
\sum_{s=1}^{N_s}
\left\|
\mathbf{d}^{\mathrm{obs}}_s
-
\mathcal{F}_s\!\left(
\mathbf{m}(\mathbf{x}_k^{\mathrm{GT}};\boldsymbol{\eta})
\right)
\right\|_2^2,
}\end{equation}

where \(N_s=8\), \(\mathbf{d}^{\mathrm{obs}}_s\) is the observation for
shot \(s\) generated at \(\boldsymbol{\eta}^{\star}\) with 28 dB colored
Gaussian noise, \(\mathbf{m}\) denotes the rock-physics map, and
\(\mathcal{F}_s\) denotes seismic forward modeling for shot \(s\).
Because this diagnostic conditions on the unknown ground-truth plume and
varies only one context component at a time, it characterizes best-case
context sensitivity rather than an operational estimator of
\(\boldsymbol{\eta}\).

\begin{figure}

\centering{

\includegraphics[width=1\textwidth,height=\textheight]{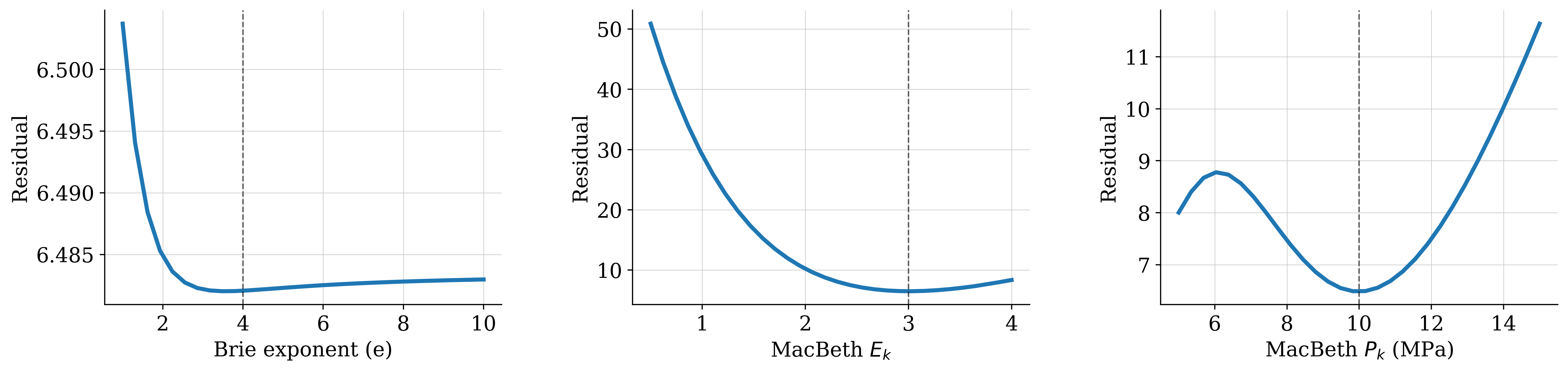}

}

\caption{\label{fig-oracle-context-sensitivity}One-at-a-time oracle
sensitivity of the eight-shot seismic data to the rock-physics context.
The saturation and pressure fields are fixed at their ground-truth
values, and each context component is swept over its prior range while
the other two are held at
\(\boldsymbol{\eta}^{\star}=(4,3,10\ \mathrm{MPa})\). Dashed lines mark
the corresponding ground-truth values. The mean per-shot squared
residual is defined in equation~\ref{eq-oracle-context-residual}.
Because the true plume is supplied, these curves characterize best-case
conditional sensitivity and do not constitute inference of
\(\boldsymbol{\eta}\) from observed data.}

\end{figure}

Fig.~\ref{fig-oracle-context-sensitivity} shows pronounced residual
variation around the ground-truth values of the MacBeth parameters
\(E_k\) and \(P_k\). In contrast, the Brie exponent \(e\) produces a
much broader and shallower basin containing its ground-truth value. For
this plume and acquisition geometry, the eight-shot data are therefore
substantially less sensitive to the saturation-mixing exponent than to
the pressure-response parameters when the plume state is known.

This diagnostic complements the acoustic cancellation behavior in
Fig.~\ref{fig-rockphysics-sensitivity}. The cancellation locus
demonstrates nonuniqueness between saturation- and pressure-induced
velocity changes when the reservoir state varies at fixed rock-physics
context. The oracle sweep instead fixes the reservoir state and measures
the seismic response to each context parameter separately. Together, the
two diagnostics show that ambiguity can arise through both state
trade-offs and unequal sensitivity to rock-physics parameters; neither
establishes joint identifiability of the state and context.

The sweep does not estimate \(\boldsymbol{\eta}\) or capture
correlations among \(e\), \(E_k\), \(P_k\), saturation, and pressure.
Operational context estimation would require joint state-context
inference or a likelihood calculation that marginalizes over plume
uncertainty; developing such a procedure is left for future work.

\end{document}